\documentclass[prd,aps,floatfix,nofootinbib,preprint ,tightenlines,superscriptaddress]{revtex4-2}
\usepackage{dcolumn}% Align table columns on decimal point
\usepackage{amsmath}
\usepackage{latexsym}
\usepackage{graphicx}
\usepackage{bm}

\def\ket#1{\mathinner{|{#1}\rangle}}

\def\svev#1{\left\langle #1\right\rangle}       % variable < >
\def\tr{{\rm tr}\,}
\def\Tr{{\rm Tr}\,}

\newcommand{\bee}{\begin{equation}}
\newcommand{\ee}{\end{equation}}
\newcommand{\beea}{\begin{eqnarray}}
\newcommand{\eea}{\end{eqnarray}}

\begin{document}

\title{Experiences with
 optimization - based methods for extracting properties of Minkowski spectral functions 
from Euclidean lattice data}
\author{Thomas DeGrand}
\affiliation{
Department of Physics, University of Colorado,
        Boulder, CO 80309 USA}
\email{thomas.degrand@colorado.edu}

\date{\today}

\begin{abstract}
A recent literature
by Lawrence; Abbott, Fields, Jay, Oare, and Saccardi; and Mutzel and Tilloy
describes techniques for
extracting properties of Minkowski spectral functions 
from Euclidean lattice data, using the lens of optimization problems.
I describe what I see from  a simple application of the method
to ideal and real lattice data sets. The method can produce very tight bounds
on energy-weighted spectral functions, bounds which often become exact
as the fluctuations in the data sets fall to zero.
\end{abstract}

%\pacs{11.15.Ha, 12.38.Gc, 12.38.Aw}
\maketitle
%%%%%%%%%%%%%%%%%%%%%%%%%%%%%%%%%%%%%%%%%%%%%%%%%%%%%%%%%%%%%%%%%%%%%%
\section{Introduction and motivation}

Over the last decade or so a literature has appeared, connecting the Euclidean
space correlation functions measured in lattice simulations with Minkowski 
space spectral densities  \cite{Hashimoto:2026emk}.
A spectral function,
call it $\rho_{AB}^{FI}(\omega)$,
 is a Minkowski space object related to a scattering amplitude,
 the correlator of two operators sandwiched between initial and final states.
 It can be expressed as a sum over intermediate states,
\bee
\rho_{AB}^{FI}(\omega) = \sum_n \svev{F|O_A|n}\svev{n | O_B|I}\delta(\omega-E_n).
\ee
A Euclidean space correlator can be written as a weighted integral over the spectral function:
\beea
C_{AB}^{FI}(t) &=& \svev{F|O_A(t)O_B(0)|I} \nonumber\\
&=& \int_0^\infty dE b_t(\omega) \rho_{AB}^{FI}(\omega)  .   \nonumber \\
\label{eq:gfromrho}
\eea
For a system in an infinite volume
\bee
b_t(\omega)=\exp(-\omega |t|);
\ee
there are many other cases with slightly different $b_t(\omega)$'s (and slightly different
defining equations).

The physics problem, expressed in its most general form, is: given knowledge of
$C_{AB}^{FI}(t)$ or some similar quantity, from a lattice simulation in Euclidean space, what can one say about
the spectral function in some channel?

Because lattice
data only exist at discrete values of $t$, the ``inverse problem'' of going from
$C_{AB}^{FI}(t)$  to $\rho_{ij}(\omega)$ as a function of the continuous variable $\omega$ is
ill defined. This problem is typically evaded either by fitting the spectral function to a model
 or by measuring a weighted integral over the spectral function rather than the spectral
 function itself. An example of the first
evasion is what is done in a usual spectroscopic calculation in finite volume:
 $\rho(\omega)$ is assumed to be a sum
of delta functions $\sum_j Z_j \delta(\omega-M_i)$.
 The second possibility is the subject of recent literature (and this little note).
The quantity of interest as
\bee
K[\rho] = \int d\omega \Tr K(\omega)\rho(\omega),
\ee
where $K(\omega)$ is a weighting function. With the  trace I am imagining that
$\rho_{ij}(\omega)$  and $K(\omega)$ have been promoted into  matrices.
 Then the problem at hand is,
given a $K(\omega)$,
what can one say about  $K[\rho]$ given a set of measurements
 $C_{AB}^{FI}(t)\pm\Delta C_{AB}^{FI}(t)$?

A fascinating recent set of papers, Refs.~\cite{Lawrence:2024hjm,Abbott:2026wdw,Mutzel:2026vyw},
replace this question by a related one: Treating the measurements
as a set of constraints, can one compute upper and lower bounds on $K[\rho]$?
This question has its own literature, originating in the subject of operations research,
and now spread into a number of areas of particle physics, notably involving
the conformal bootstrap,
but much more.

I found Ref.~\cite{Abbott:2026wdw} particularly inspirational. They develop a great deal of
formalism, identify some striking results from the mathematics literature,
and look at a large number of examples. The issue that $\rho(\omega)$ is defined
for continuous $\omega$ while the constraints come from discrete $t-$ values is solved in a 
novel way: $K(\omega)$ and the $b_t(\omega)$'s
are expressed as  polynomials in some variable, call it $x$, and the discrete index 
is the exponent of a term $x^n$ in the polynomial.
A  consequence of
 the approach of  Refs.~\cite{Abbott:2026wdw}  and
\cite{Mutzel:2026vyw} 
is that the bounds of $K[\rho]$ for the case of noisy data ($\Delta C_{AB}^{FI}(t) \ne 0$)
 are smooth and well behaved
as $\Delta C_{AB}^{FI}(t) \rightarrow 0$ and reduce to the (separately formulated)
 solution for exact data,
at the cost of a single nuisance parameter. This seems to me to be quite different from
earlier algorithms for computing properties of spectral functions.

It looked like a topic well worth exploring.

 This note describes some things I found. One point de-emphasized in Ref.~\cite{Abbott:2026wdw}
was the application to real Monte Carlo based QCD data, so that is where I settled.
 The subject is very broad: directions to go include the choice of a problem to solve,
the choice of a weighting function $K(\omega)$, the choice of a data set, and so on.
 I tried to make the physics problem as simple as possible. This means that
I looked at the following systems:
\begin{enumerate}
\item Data points are typical lattice two point functions, a single kind of correlator
(rather than a matrix of correlators)
\item All the correlators are real (the usual situation with lattice data; the imaginary parts
average to zero due to discrete lattice symmetries)
\item The correlators should be diagonal; $A=B$ in Eq.~\ref{eq:gfromrho}
and $\ket{I}=\ket{F}$ the vacuum so that $C_{AB}^{FI}(t)\ge 0$.
\item Data sets are ones where $\rho(\omega)$ is already known, so $K[\rho]$ is also known
\end{enumerate}
The last item is achieved using the small lattices from
various  exploratory  studies  I have archived, with order 100 stored configurations
with lattice spacings of around 0.1 fm and lattice volumes $L^3\times T$ where $L=24$ and $T$=
32. In these cases $\rho(\omega)$ consists of a single well-isolated delta function associated with the
lightest state in the channel, plus a ``nuisance region'' at the cutoff scale which is hard to analyze;
presumably there is a mix of unresolved excited states.

I can also simplify the notation from Eq.~\ref{eq:gfromrho}. I will discard all the indices
call the value of the
data point $\hat C(t)$ and the theoretical expectation $C(t)$.

These choices, plus the formalism of the solution method, suggest strongly that the problem
should be formulated not in terms of $\omega$ but in terms of $x=\exp(-\omega)$.
This is because the problem is to be recast as a ``polynomial matrix problem:'' there
is  a symmetric matrix which is constrained to be positive semi-definite (all its eigenvalues
are greater than or equal to zero: this is written as $M\succeq 0$).
 This is reminiscent of the proposal of Ref.~\cite{Gambino:2020crt}, which amounted
to writing $K(\omega)$ as a power series in the $\hat C_t$'s.

I am particularly interested
in $K(\omega)$'s which are built with  tunable parameter(s) (call them $\Omega$) which can be used as
a ``window'' to select different energy ranges in $\rho(\omega)$. When necessary, I will write the
observable as $K[\rho;\Omega]$.

So, here is a list of questions to answer:
\begin{enumerate}
\item How tight are the bounds on $K[\rho]$, for typical data sets and interesting $K(\omega)$'s?
\item Is it possible to compute a $K[\rho;\Omega]$ from a narrowly-peaked $K(\omega)$?
\end{enumerate}

The answers to these questions are (1) they can be very tight and (2) 
I could not deal with narrowly-peaked $K(\omega)$'s.
One  result, not emphasized by  Ref.~\cite{Abbott:2026wdw}, is that 
when $\rho(\omega)= \sum_i Z_i \delta(\omega-M_i)$, a sum of
a small number of poles, in the limit of exact data the upper and lower
bounds on $K[\rho]$ collapse on each other and $K[\rho] =\sum_i Z_i K(M_i)$.
\footnote{According to Will Jay (private communication) the statement is that with $2N+1$ constraint points,
$K[\rho]$ is exactly reconstructed as a sum over $K(\omega_i)$'s when $\rho(\omega)$ is 
a sum of $N$ delta functions.}
Another result is that
studies with ideal data sets with tunable errors on the data points show that the upper and
lower bounds reduce smoothly to the exact
result as the errors are tuned to zero.

The computational bottleneck I encountered was that my implementation of the solution method
I took from  the literature (the interior point method)
is not very stable. The conformal bootstrap literature (notably Ref.~\cite{Simmons-Duffin:2015qma})
deals with this problem by using extended-precision arithmetic; so does Ref.~\cite{Abbott:2026wdw}.
I am mostly interested in extracting bounds on $K[\rho]$ from real lattice data sets, where the
fractional error on a typical correlator is in the range 0.1 to 2 per cent. It seemed to me that
noise at this level was telling me that one should not be asking for solutions with higher accuracy,
so I just worked in double precision and attempted to live with low accuracy solutions.
I was able to solve all the problems I set myself (which will be described below). However, I was
 not able to find
satisfactory solutions when $K(\omega)$ had a  narrow, peaked structure.

I have to qualify these remarks with a disclaimer: even in my suite of cases there are many
variables to tune. In addition to the usual choices made in a lattice simulation associated
with stability (such as the $t$ values included in a fit) there are choices of a 
functional form for $K(\omega)$ plus many additional nuisance parameters associated with the
solution algorithm. When faces with a choice, I always tried to pick the most  naive possibility.

Let us begin.
Sec.~\ref{sec:methodology} describes the solution method. This is just a compilation of
results from the literature, to spare readers the effort of doing their own literature search.
Then Sec.~\ref{sec:results} shows examples of constructions of bounds of $K[\rho]$,
 first for
ideal data and then for real lattice datasets.

\section{Four steps from  the problem to its attempted solution\label{sec:methodology}}

\subsection{The problem(s) and Lagrange duality}

The  physics problem we want to solve are to construct bounds on $K[\rho]$ given some
user-provided $K(x)$ or $K(\omega)$. There are two alternatives:
\begin{enumerate}
\item Exact data: there are exact constraints given by inputs from data.
\item Noisy data: the algorithm attempts to deal with statistical fluctuations in the input data.
\end{enumerate}
In both cases it is still the case that $\rho(\omega)\ge 0$ for some range of $\omega$.
 This constraint, and the constraints from data, will be fixed by  Lagrange multipliers.
The solution has two ingredients.

First, when a Lagrange multiplier encodes an inequality constraint, the Lagrange multiplier
also has an inequality constraint. For example, the positivity of $\rho(\omega)$ can be fixed by
including a Lagrange multiplier $\mu(\omega)$, and (with the conventions as written below),
 $\mu(\omega)$ must also be
positive.

Second, the distinction between a equation encoding a bound  (minimize $K[\rho]$) and a constraint
equation is somewhat semantic. The  ``primal problem'' (the problem in the first paragraph of this
section) can be converted into a ``dual problem'' involving the Lagrange multipliers.
Typical approaches in this genre involve working simultaneously with both primal and dual problems.

I will write (again)
\beea
K[\rho] &=& \int d\omega K_i(\omega) \rho_i(\omega) \nonumber \\
\mu[\rho] &=& \int d\omega \mu_i(\omega) \rho_i(\omega) \nonumber \\
\eea
in terms of a continuous energy $\omega$ and a discrete
 index $i$ which allows $K$ and $\rho$ to include $i=1,\dots n$ kinds
of correlators and spectral functions.
The appropriate Lagrangian is
\beea
L_0(\rho;\mu) &=& K[\rho] - \mu[\rho] \nonumber\\
&=& \int d\omega[K_i(\omega) - \mu_i(\omega)] \rho_i(\omega). \nonumber\\
\eea

Then the constraint of the exact data for each $it$ value
\bee
\hat C_{it} =C_{it}[\rho] = \int d\omega b_{it}(\omega)\rho_i(\omega)
\ee
 is implemented with a set of
individual Lagrange multipliers. The constraint term in the Lagrangian is
\bee
L_E(\rho;\lambda_{it}) = \sum_{it} \lambda_{it} [\int d\omega b_{it}(\omega)\rho_i(\omega)- \hat C_{it}]
\ee
and the complete object to minimize is
\beea
L(\rho;\mu,\lambda) &=&  L_0(\rho;\mu) + L_E(\rho;\lambda) \nonumber\\
&=& \int d\omega[K_i(\omega) - \mu_i(\omega) - \sum_{it} b_{it}(\omega) ] \rho_i(\omega)
 + \sum_{it} \lambda_{it} \hat C_{it} \nonumber \\
\eea
Setting $\partial L/\partial \rho_j(\omega)=0$ gives us our dual problem. We have
the following set of equations,  corresponding to Eq.~18 and 27 of Ref.~\cite{Abbott:2026wdw},

Primal problem:
\beea
\rm{minimize} \ & & K[\rho] \nonumber\\
\rm{subject \ to:} \ & &  C_{it}[\rho]=\hat C_{it} \nonumber\\
& & \rho\ge 0 \nonumber\\
\label{eq:afjos0p}
\eea
Dual problem:
\beea
\rm{maximize} \  & & \sum_{it} \lambda_{it} \hat C_{it}   \nonumber \\
\rm{subject \ to:} \ & &  K(\omega) - \sum_{it} \lambda_{it}  b_{it}(\omega)  \succeq 0 \nonumber\\
\label{eq:afjos0d}
\eea

Now for the case of data with errors.
 Refs.~\cite{Abbott:2026wdw,Mutzel:2026vyw} deal with this in a way which takes us back to
the pre-existing optimization literature. Work with a single correlator for the next couple of lines.
Replace the
\bee
\rm{subject \ to:} \   C_t[\rho]=\hat C_t
\ee
line by
\bee
\rm{subject \ to:} \   ||C_t[\rho]-\hat C_t||_\Sigma \leq \sigma_0
\ee
where $\sigma_0$ is a free parameter and
\bee
||C_t[\rho]-\hat C_t||_\Sigma =(C_t[\rho]-\hat C_t)^T\Sigma^{-1} (C_t[\rho]-\hat C_t)
\ee
is a measure of the fluctuations. $\Sigma$ is the actual error matrix
of the data set. The constraint can be encoded in a constraint on the Schur complement matrix
\bee
\Gamma[\rho]=\begin{pmatrix} \Sigma &  C_t[\rho]-\hat C_t \\
  (C_t[\rho]-\hat C_t)^T & \sigma_0^2 \end{pmatrix}  \succeq 0.
\ee
Presumably, the solution  (the output $K[\rho]$)  will depend on $\sigma_0$.
 This dependence will have to be checked in an actual calculation.

We can break the matrix apart,
\bee
\Gamma[\rho] = \Gamma_0 + \sum_{it} \Gamma_{it} \int d\omega b_{it}(\omega)\rho(\omega)
\label{eq:break}
\ee
where
\bee
\Gamma_0 = \begin{pmatrix}  \Sigma &  -\hat C_t \\
  -\hat C_t^T & \sigma_0^2 \end{pmatrix}
\ee
and
\bee
\Gamma_{it}\sim  \begin{pmatrix}  0 &  \delta_{k,it} \\
  \delta_{k,it} & 0 \end{pmatrix}
  \label{eq:gammait}
\ee
is an off diagonal matrix with only an entry at the $C_{it}[\rho]$ location.
We impose the constraint on $\Gamma[\rho]$ with a single positive semidefinite
 matrix Lagrange multiplier $\Lambda$,
\bee
L_I(\rho;\lambda) = \Tr \Lambda (\Gamma_0 + \sum_{it} \Gamma_{it} \int d\omega b_{it}(\omega)\rho(\omega))
\ee
and then we have a complete Lagrangian
\beea
L(\rho;\mu,\lambda) &=&  L_0(\rho;\mu) + L_I(\rho;\Lambda) \nonumber\\
&=& \int d\omega[K_i(\omega) -
\mu_i(\omega) -\Tr \Lambda \sum_{it}\Gamma_{it} b_{it}(\omega) ] \rho_i(\omega)
 - \Tr \Lambda \Gamma_0   . \nonumber  \\
\eea
The usual variation of $L$ with respect to $\rho(\omega)$ gives us the pair of equations

Primal problem:
\beea
\rm{minimize} \ & & K[\rho] \nonumber\\
\rm{subject \ to:} \ & & \Gamma[\rho] \succeq 0  \nonumber\\
& & \rho\ge 0 \nonumber\\
%\label{eq:afjos0p}
\eea
Dual problem:
\beea
\rm{maximize} \  & &    - \Tr \Lambda \Gamma_0     \nonumber \\
\rm{subject \ to:} \ & &  K(\omega) - \Tr \Lambda \sum_{it}\Gamma_{it} b_{it}(\omega) \succeq 0 \nonumber\\
  &   &  \Lambda \succeq 0
%\label{eq:afjos0d}
\eea
The $\Lambda \succeq 0$ constraint is a sticking point, not present with exact data.

The issue with either of these optimization problems is that $\omega$ is a continuous variable,
and the constraint equation is supposed to be satisfied at all values
of $\omega$ over some range dictated by the physics. To actually solve either problem, the
continuous variable has to be replaced
by a discrete variable.

\subsection{From dual problem to polynomial matrix problem}
We can replace the continuous variable $\omega$ by a discrete variable if we rewrite 
either of the physics problems as a ``polynomial matrix problem,''
meaning that all the entries in the primal and dual problems are
polynomials. Since $b_{it}(\omega)=\exp(-\omega t)$, a natural change of variables is to
$x=\exp(-\omega)$, $b_t(\omega)=x^t$.

The ``primal polynomial matrix problem'' in the notation of Ref.~\cite{Simmons-Duffin:2015qma} is
\beea
\rm{maximize} \  & &  b_i y_i, i=1,\dots,N  \nonumber \\
\rm{subject \ to:} \ & & M_j^0(x)+\sum_{n=1}^N y_n M_j^n(x)  \succeq 0 \nonumber\\
\label{eq:ppmp}
\eea
for all $x$ in some continuous range of values.
 The labels run $1\le j \le J$ and $1\le n \le N$ and
\bee
M_j^n(x)=\begin{pmatrix}
P^n_{j,11}(x) & P^n_{j,12}(x) &\dots & P^n_{j,1 m_j}(x) \\
P^n_{j,21}(x) & P^n_{j,22}(x) &\dots & P^n_{j,2 m_j}(x) \\
\dots        &  \dots         &\dots & P^n_{j,m_j m_j}(x) \\
\end{pmatrix}
\ee
is a positive semidefinite symmetric matrix and $P^n_{j,lm}(x)$ is a polynomial in $x$.
Note that the constraint is ``affine'' in the $y_n$'s.
With a suitable choice of variables, this is Eq.~\ref{eq:afjos0d} with some re-labeling.

\subsection{From polynomial matrix problem to semidefinite programming problem}

We now have to replace the continuous variable $x$ with a set of discrete variables.
The end result will be  a ``semidefinite programming problem.'' For the next few
paragraphs, forget that there is a continuous variable $x$ to deal with; assume that all
unknowns carry a discrete index.

Semidefinite programming replaces the positivity of a variable like $x_i$ with
positivity of a matrix, call it $X$: I will follow the situation that $X$ is
symmetric.
One of the ``subject to''
lines  will
serve to define  the matrix $X$ in terms of the $x_i$'s.

Ref.~\cite{Simmons-Duffin:2015qma} defines the system of equations to be solved as

Primal problem:
\beea
\rm{minimize} \  & & c_j x_j, j=1,\dots,p  \nonumber \\
\rm{subject \ to:} \ & &  B_{ij}x_i= b_j, j=1,\dots,n \nonumber\\
\rm{definition \  of \ X:} \ & & X=\sum_{j=1}^p A(j) x_j - C \nonumber\\
& & X \succeq 0 \nonumber\\
\label{eq:sdp}
\eea
Dual problem:
\beea
\rm{maximize} \  & & \Tr CY + b_i y_i, i=1,\dots,n  \nonumber \\
\rm{definition \  of \ Y:}  \ & & \Tr A(l)Y + B_{li} y_i= c_l,  l=1,\dots,p \nonumber\\
& & Y \succeq 0 \nonumber\\
\label{eq:sdd}
\eea
In these equations there are a set of $k \times k$ matrices $X$, $Y$, $C$, and $A(l)$
for $l=1,\dots p$. $x_j$ and $c_j$ are vectors with $j=1,\dots,p$ and
$b_i$ and $y_i$ are vectors with $i=1,\dots,n$. $B_{ij}$ is a
 matrix with $i=1\dots p$, $j=1\dots n$.
In this formulation the $x_i$ and $y_i$ variables are themselves unconstrained, or better said,
bounds on their values come from the constraints $X \succeq 0$, $Y \succeq 0$.

There seem to be many variations of these problems in the literature.

Ref.~\cite{Simmons-Duffin:2015qma} displays an exact transcription between Eq.~\ref{eq:ppmp} and
Eq.~\ref{eq:sdp}. Since Eq.~\ref{eq:sdp} requires variables with integer indices, the
discrete index which must appear at the end of the story will  be
 the degree of the polynomials making up $M^n_j(x)$.
This transcription is used extensively by  Ref.~\cite{Abbott:2026wdw}
but not by Ref.~\cite{Mutzel:2026vyw}.

The translation
starts by defining $q_m(x)$ to be a polynomial of degree $m$ in $x$. The easiest example
 is just $q_m(x)=x^m$. Then build a vector
\bee\vec q_\delta(x)=(q_0(x),q_1(x),\dots q_\delta(x))
\ee
and a dyadic, a $(\delta_i+1)\times (\delta_1+1)$ matrix,
\bee
Q_\delta(x)=q_\delta(x) q_\delta(x)^T= \begin{pmatrix}
 1 & x & x^2 & \dots x^\delta \\
 x & x^2 & \dots &\dots \\
 \vdots & \vdots & \vdots & \vdots \\
 \dots & \dots & \dots & x^{2\delta} \\
\end{pmatrix}
\ee
%\vdots \ddots
which encodes the ingredients for a polynomial of degree $2\delta$.
Then introduce the two integers ($[]$ for integer division)
$\delta_1=[\frac{d}{2}]$, $\delta_2=[\frac{d-1}{2}]$ and a pair of positive semidefinite
 symmetric matrices
$Y_i$ of size $(\delta_i+1)\times (\delta_i+1)$ to write a polynomial of degree $d$ as
\bee
P(x)=f_1(x)\Tr[Y_1 Q_{\delta_1}(x)] + f_2(x) \Tr[ Y_2 Q_{\delta_2}(x)] .
\label{eq:py}
\ee
The trace will be what appears in Eq.~\ref{eq:sdd}.
%\vdots \ddots
The functions $f_i(x)$ depend on the range of $x$. For $x\ge 0$ $f_1(x)=1$ and $f_2(x)=x$.
This  is what Ref.~\cite{Simmons-Duffin:2015qma} works with.
The situations for other desired ranges of $x$ are given in Ref.~\cite{Abbott:2026wdw}.
An important one is $0\le x \le 1$:
\bee
P(x)=\Tr[Y_1 Q_{\delta_1}(x)] + x(1-x) \Tr[ Y_2 Q_{\delta_2}(x)] .
\label{eq:py01}
\ee
where
$\delta_1=\frac{d}{2}+1$, $\delta_2=\frac{d}{2}$ if $d$ is even,
$\delta_1=\delta_2 =  [\frac{d}{2}]+1$ if $d$ is odd.

We now promote this expression into one for as $m\times m$ polynomial matrix of degree $d$.
$Y_1$ and $Y_2$ become $m(\delta_i+1)\times m(\delta_i+1)$ positive symmetric matrices.
The polynomial-encoding matrix is $Q_{\delta_i}(x) \otimes {\rm 1}_{m\times m}$ -- better
to think of $Y$ as an $m\times m$ matrix whose entries are
$(\delta_i+1)\times (\delta_i+1)$ matrices -- and
\bee
M(x)= f_1(x)\Tr[Y_1 (Q_{\delta_1}(x) \otimes {\rm 1}_{m\times m})] +
 f_2(x) \Tr[ Y_2(x) Q_{\delta_2}( \otimes {\rm 1}_{m\times m})] ,
\ee
pretty much just the enlargement of Eq.~\ref{eq:py}.
Again the trace is only taken over the $\delta$ components.

Now go back to the polynomial matrix problem. Look at the equation of constraint
$M_j^0(x)+\sum_{n=1}^N y_n M_j^n(x) \succeq 0$ and pick out the $rs$ component.
The sum will involve two $Y$'s per $j$, for $j=1$ to $J$:
\bee
P^0_{j,rs}(x)+ \sum_n y_n P^n_{j,rs}(x) =
f_1(x)\Tr[Y_{2j-1} (Q_{\delta_{1j}}(x) \otimes E_{rs})] +
 f_2(x) \Tr[ Y_{2j} x Q_{\delta_{2j}}(k) \otimes E_{rs}]
\ee
plus a projector to pull out the $rs$ entry of the $Y_i$'s, thought of as
 $m\times m$ matrices:
\bee
E_{rs}^{ij}= \frac{1}{2} \left( \delta^i_r \delta^j_s + \delta^j_r \delta^i_s\right).
\ee
And finally we are at the crux. The left side is a polynomial of degree $d$ in $x$.
 We presumably know the polynomial coefficients
on the left side of the expression. The right side is also a polynomial of degree $d$ in $x$.
The equality of the  polynomials can be set by evaluating the expressions at a set of
$d_j+1$ $x$ values, $x_k$, $k=0$ to $d_j$. The constraint equations become
\bee
P^0_{j,rs}(x_k)+ \sum_n y_n P^n_{j,rs}(x_k) =
f_1(x)\Tr[Y_{2j-1} (Q_{\delta_{1j}}(x_k) \otimes E_{rs})] +
 f_2(x) \Tr[ Y_{2j}  Q_{\delta_{2j}}(x_k) \otimes E_{rs}].
\ee
We can now  rewrite the constraint equation as in Eq.~\ref{eq:sdd}. It is convenient to write $Y$
as a single block-diagonal positive semidefinite matrix: the choice
 of embedding seen in the literature is
\bee
Y=\begin{pmatrix} Y_1 & 0 & 0 & \dots &0 \\
                   0 & Y_2 & 0 &\dots &0\\
                   \vdots & \vdots & \vdots & \ddots & \vdots \\
                    0 & 0 & \dots  & \dots  &Y_{2J} \\
\label{eq:blockdiagY}
\end{pmatrix} .
\ee 
$X$ $A(l)$, and $C$ ($C=0$, actually, for this example) have the same block form as $Y$.
They are all $(m_j(\delta_i+1)) \times (m_j(\delta_i+1))$ matrices.
There are $p$ constraints, one for every $0\le k \le d_j$, $0\le r \le s < m_j$. We can
write this schematically as $p(j,r,s,k)$. With
\bee
\Tr A(p)Y + (B y)_p= c_p
\ee
we have
\bee
c_{p(jrsk)} =- P^0_{j,rs}(x_k)
\ee
\bee
B_{p(jrsk),n}=P^n_{j,rs}(x_k)
\ee
and
\bee
A(p(jrsk))=\begin{pmatrix}
0   & 0    & 0 &\dots  0 \\
\vdots & \vdots & \vdots & \vdots & \vdots \\
0 & (Q_{\delta_{1j}}(x_k) \otimes E_{rs}) & 0 &\dots & 0 \\
0 & 0 & (Q_{\delta_{2j}}(x_k) \otimes E_{rs}) & \dots & 0 \\
\vdots & \vdots & \vdots & \vdots & \vdots \\
0   & 0    & 0 &\dots  0 \\
\end{pmatrix}
\ee
The non-generic and block diagonal form of $Y$, $A(p)$,and  $X$ allow coding tricks to
stabilize and speed up the algebra in the solution of the system of equations (to be described next).
So far, this is a completely general translation dictionary for any problem
which begins as a polynomial matrix
problem.

\subsection{Solving the semidefinite programming problem with the interior point method}
A standard mode of solution for linear programming or semidefinite programming problems'
 is called the ``interior point method'' and the solution to the specific
primal - dual pair   Eqs.~\ref{eq:sdp}-\ref{eq:sdd}
  is laid out in Ref.~\cite{Simmons-Duffin:2015qma}.  Let me list it for convenience.
Start with the set of constraints:
  \beea
  0 &=& \sum_i A_i x_i -X -C \nonumber \\
  0 &=& b - B^T x \nonumber \\
  0 &=& c - \Tr A_p Y - (By)_p \nonumber \\
  0 &=& \mu I - XY .\nonumber \\
\label{eq:begin}
  \eea
 The
 last equation is ``extra.'' There is a constraint
called the ``complementary condition'' that $\Tr XY=0$ in the true answer.
This is relaxed during the iteration, giving the last equation in \ref{eq:begin}:
 $I$ is the matrix identity and $\mu$ is a parameter which
tunes the evolution to stay on a ``central path'' away from boundaries
 imposed by the constraints. (I am skipping a long story, of course.)
In the algorithm $\mu$ is tuned ever smaller as the iterations proceed.

  The iteration is basically Newton's method. Expanding our equations to linear order we have
  \beea
  X+dX &=& \sum_i A_i(x_i+dx_i) - C   \nonumber\\
  B^T(x+dx) &=& b  \nonumber\\
  \Tr A_p (Y+dY)- (B(y+dy))_p &=& c_p  \nonumber\\
  XY + XdY + dX \  Y &=& \mu I.   \nonumber\\
  \label{eq:lin}
  \eea
It is useful to introduce a set of residues $P$, $p$, $d$ and $R$:
  \beea
  P &=& \sum_i A_i x_i -X -C \nonumber \\
  p &=& b - B^T x \nonumber \\
  d_p &=& c - \Tr A_p Y - (By)_p \nonumber \\
  R &=& \mu I - XY .\nonumber \\
  \eea
A little algebra turns Eq.~\ref{eq:lin} into a set of equations involving the residues
  \beea
  \begin{pmatrix} S & -B_p\\ B_p^T & 0 \\ \end{pmatrix}
 \begin{pmatrix} dx \\ dy \\ \end{pmatrix}
 &=&  \begin{pmatrix} -d - \Tr(A_p Z) \\ p \\ \end{pmatrix} \nonumber \\
  dX &=& P + \sum_i A_i dx_i \nonumber \\
  dY &=& X^{-1}(R-dX \ Y) \nonumber \\
\label{eq:tosolve}
  \eea
  where
  \beea
  Z &=& X^{-1}(PY-R) \nonumber \\
  S_{ij} &=& \Tr(A_i X^{-1} A_j Y)  .\nonumber \\
\eea
$S$ is called the ``Schur complement'' matrix in the literature. The rubric for solution is to
 first find $dx$ and $dy$, then to use them to find $dX$ and $dY$.
The centering parameter $\mu$ is set to decrease with iteration.

My implementation is copied from Sec.~2.4.4 of Ref.~\cite{Simmons-Duffin:2015qma}.
 I choose an intial solution point for the semidefinite problem
of $x_i=y_j=0$ for all $i$, $j$ and
$X$ and $Y$ equal to the identity matrix. At each step in the iteration I compute the
 primal error
\bee
E_p= max_{i,j}\{|p_i|, |P_{ij}|\},
\ee
the dual error
\bee
E_d=max_i\{|d_i|\},
\ee
and the rescaled  ``duality gap'' $D$, proportional to the difference between the primal objective
 $O_p=c\cdot x$ and the dual objective $O_d=\tr CY + b \cdot y$,
\bee
D=\frac{O_p-O_d}{max\{1,|O_p+O_d|\} }
\ee
I  define a convergence criterion $\epsilon$ to terminate the iteration when
 $E_p$, $E_d$ and $D$ are all less than $\epsilon$.  (One could take different cutoff points for these
quantities, of course.)

Besides the choice for $\mu$,
``nuisance parameters'' include the choice of matching parameters $x_k$ from polynomial matrix problem to 
the semidefinite case. The solution of the algorithm did not depend on that choice. (This is as it is supposed
to be, but it was a good check that things were working.) The choice of the $x_k's$ did affect the convergence
of the algorithm -- sometimes.

All of the matrices ($X$, $Y$, $C$, $P$, $R$, $Z$) have the block diagonal form of Eq.~\ref{eq:blockdiagY}. I stored them
as a structure of
individual real symmetric matrices and performed all the  matrix manipulations in their basis.
I used Cholesky decomposition in the basis to invert them. Breaking the matrices into their blocks aided against
numerical roundoff which would otherwise drive the matrices away from positive definiteness.
The matrix equation in the set Eq.~\ref{eq:tosolve}
was solved using LU decomposition.
Since my systems were not too large, I didn't implement anything special with regard to sparsity of the submatrices.

I implemented the Mehrota predictor-corrector algorithm \cite{Mehrota} in the iteration. Sometimes this resulted in
slightly better convergence.

\subsection{Back to the problem of noisy data}

The noisy-data problem is more complicated, due to the $\Lambda \succeq 0$ constraint.
Ref.~\cite{Abbott:2026wdw} suggests the following approach: Recall the breakup
of $\Gamma[\rho]$ as in Eq.~\ref{eq:break}.
Write $\Lambda$ as
\bee
\Lambda = \frac{1}{2}\begin{pmatrix}  \Lambda_\Sigma &   \Lambda_t \\
  \Lambda_t^T & \Lambda_0 \end{pmatrix} .
\ee
It is  helpful to represent the components of $\Lambda_t$ in the same way that they
appear in the exact-data problem. To do this, fix them with yet another set of Lagrange multipliers. The
function to minimize is
\beea
L(\rho;\mu,\lambda) &=&  L_0(\rho;\mu) + L_I(\rho;\Lambda) \nonumber\\
&=& \int d\omega[K_i(\omega) -
\mu_i(\omega) -\Tr \Lambda \sum_{it}\Gamma_{it} b_{it}(\omega) ] \rho_i(\omega)
 - \Tr \Lambda \Gamma_0  - \sum_{it} J_{it}(\Tr \Gamma_m  \Lambda - y_m ) . \nonumber  \\
\eea

The dual problem is
\beea
\rm{maximize} \  & &    - \Tr \Lambda \Gamma_0     \nonumber \\
\rm{subject \ to:} \ & &  K(\omega) - \Tr \Lambda \sum_{it} y_{it} b_{it}(\omega) \succeq 0 \nonumber\\
 & & \Tr \Gamma_m \Lambda - y_m = 0 \nonumber \\
  &   &  \Lambda \succeq 0 .
%\label{eq:afjos0d}
\eea
The first  constraint can be converted into a semidefinite programming problem with a $k\times k$ matrix $Y$ and its associated
$A(l)$'s (for $l=1$ to $p$),
 $B$'s and $c$'s. But this is still not a semidefinite programming problem.
 To get there, bundle $Y$ and $\Lambda$ into a
giant matrix
\bee
Y' = \begin{pmatrix} Y & 0 \\ 0 & \Lambda \end{pmatrix}
\ee
which still obeys $Y' \succeq 0$. There will now be $p'=p+N$ constraints; the first $p$ involve
a set of the $A$'s
\bee
A'(l)= \begin{pmatrix} A(l) & 0 \\ 0 & 0 \end{pmatrix}
\ee
and the last $N$ involve
\bee
A'(l)= \begin{pmatrix} 0 & 0 \\ 0 & \Gamma_m \end{pmatrix}.
\ee
The object to be maximized is $\Tr C Y'$ where
\bee
C= \begin{pmatrix} 0 & 0 \\ 0 & \Gamma_0 \end{pmatrix}.
\ee
This is now a standard semidefinite programming problem.

And finally, the primal problem is the minimization of $K[\rho]$. To bound $K[\rho]$  from above,
minimize $ -K[\rho]$; that is, replace $K(\omega)$ by $-K(\omega)$. This will simply flip the
signs of the semidefinite programming parameters $c_l$ in Eq.~\ref{eq:sdd}.

\section{ Examples\label{sec:results}}

\subsection{Simplicity defined, and its consequences}
The goal of this note is (stated again) to compute bounds on $K[\rho]$ with real Monte Carlo data on lattice which,
although small in size, have been already used in other calculations of phenomenological objects. In these lattices
$\rho(\omega)$ is already known: there is a delta function $\rho(\omega)=Z\delta(\omega-M)$ at an isolated mass value
(corresponding to the lightest state with the quantum numbers of the source and sink) plus a	 ``nuisance region''
at higher $\omega$, consisting of possible excited states and cutoff effects. The nuisance
region is not part of the desired physics goal. Before looking at real Monte Carlo generated data 
sets I will consider idealized
ones which resemble them.

So ``simplicity'' means, first, that the variable in the polynomial matrix problem Eq.~\ref{eq:ppmp} 
is chosen to be $x=\exp(-\omega)$ and the data which constrains the model is just the value of
a single correlator at individual time steps, $M_j^n(x)=x^{t_n}$. This says that $J=1$ (a single index)
so the polynomial matrix is just a polynomial.

The next ingredient is not really simplicity, but a physics interest: it would be nice to have a $K(x)$ with a peak,
call it $K(x;\Omega)$, with the idea that the averaging is a ``windowing'' which weighs $\rho(\omega)$
at a particular value of energy. This raises two issues: First, $K(x)$ has to be (related to a) a polynomial in $x$.
However, if $K(x)$ is strongly peaked, the polynomial has to be one of high order. This in turn means that the matrices
in the semidefinite programming problem become large and the solution problem becomes delicate. However,
a broad $K(x;\Omega)$ will receive contributions both from the physics region and the nuisance region. It is desirable to
suppress the nuisance region contribution from the start. So what I did (and I know this is an arbitrary choice; readers are invited
to find their own solutions to the problems I just listed) was to start with a Lorentzian in $\omega$
with a tunable maximum
at some $\omega=\Omega$ or $x=\exp(-\Omega)$, with a tunable shape. This is
\bee
S(x,\Omega,\Delta) = \frac{\Delta}{\pi}[ \frac{1}{(\Omega + \log x)^2+\Delta^2} ]
\label{eq:lorentz}
\ee
To get a polynomial in $x$,  fit it to a sum of Chebyshev polynomials in $x$ in the usual way:
for each value of $\Omega$ and $\Delta$
do the initial fit for $0<x<1$ to very high order,
 then truncate it to some low order, which I will call $N_{cheb}$.
Typically, small $\Delta$'s require large $N_{cheb}$ to produce a  $K(x)$ which is narrow in $\Omega$.
When $N_{cheb} < N_{max}$ the degree of the polynomial function in the constraint is $N_{max}-1$.
This still does not separate the nuisance region from the physics one, so I adopted
the usual spectroscopic procedure of only keeping a set of larger $t$ values,
 $t_{min} \le t \le t_{max}$: to do this, define 
\bee
K(x)= x^{t_{min}} \bar K(x)
\ee
 and divide out
the $x^{t_{min}}$: this leaves the polynomial matrix problem to be solved as
\bee
\bar K(x) - \sum_{i=0}^{N_{max}} x^{t_i-t_{min}} y_i \ge 0
\label{eq:defineks}
\ee
where of course $t_0=t_{min}$ and $N_{max}=t_{max}-t_{min}$.
This lowers the order of the polynomial function, at the cost of distorting $K(x)$. In
 the presence of a $\rho(\omega)$ which is a single exponential, the distortion is only a rescaling.

\subsection{Stability in the interior point algorithm, for the systems studied}
\begin{figure}
\begin{center}
\includegraphics[width=0.8\textwidth,clip]{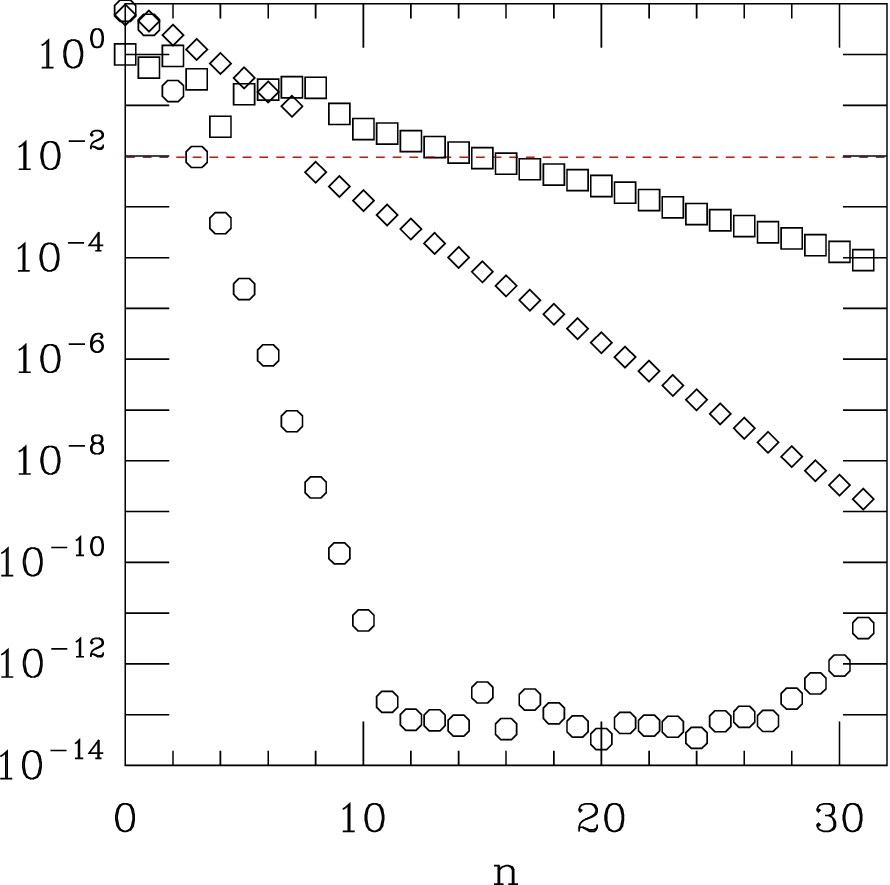}
\end{center}
\caption{ A typical time history of my interior point algorithm, on an actual Monte Carlo data set
(a rho correlator at $\beta=5.4$, $\kappa=0.127$; see text for details). Squares show the
 duality gap, diamonds show the primal error, and octagons show the dual error.
The red dashed line shows the value of $K[\rho;\Omega]$ computed by the algorithm.
\label{fig:convergence}}
\end{figure}

Interior point methods are famously unstable but with care I was able to deal with this problem.
A picture of the various convergence criteria for a typical system I analyzed 
(involving real Monte Carlo data) is shown in 
Fig.~\ref{fig:convergence}. This is a reconstruction of the vector spectral function at one value of $\Omega$
using a set of $\beta=5.4$ $\kappa=0.127$ point to point
propagators (see Sec~\ref{sec:details} for more details). 

Time steps $4\le t \le 10$ are used in the reconstruction. The smearing function is a
 fourth order Chebyshev approximation to
the Lorentzian in Eq.~\ref{eq:lorentz} with $\Delta=0.3$; $\Omega=0.6$.
This is a polynomial matrix problem of degree 6. The odd and even $J$ $Y_J$'s have dimension 4 and 3. 
Adding in the Schur matrix for the errors there are 14 semidefinite problem constraints.
Then the block matrices have degree 4, 3, and 8. 
 So, referring to the text just below Eq. ~\ref{eq:sdd}, $k=15$, $p=14$ and $n=7$.

In the plot, squares  show the duality gap, diamonds show the primal error, and octagons show the dual error. The computed lower bound on $K[\rho;\Omega]$ 
at convergence is about 0.0095
and this is shown on the graph as the horizontal dashed line.
In nearly all cases, the order of the various convergence criteria is as in the plot: the duality gap is almost always much greater than the primal
error,  which in turn is almost  much greater that the dual error. The graph tells us that the dual error, which drops basically to machine precision,
is beginning to drift up at large iteration count  due to rounding. This will eventually infect the whole algorithm. However, this is just a  warning that I am asking for too
much accuracy.  When I set the convergence criterion to $\epsilon=0.0001$ the  duality gap is about $6\times 10^{-5}$,
which I would argue is sufficient for this determination of $K[\rho;\Omega]$.

\subsection{Tests with ideal data}

My first tests were calculations of the spectral function from  correlation functions with two
exponentials,
\bee
C(t)= Z_1 \exp(-M_1t) + Z_2 \exp(-M_2t).
\ee
The correlators could be exact or with a tunable uncertainty. Since I will consider real data next,
I will just take a model uncertainty which is diagonal in $t$ and just a constant multiple
of the data, $\Delta C(t)=f C(t)$. This is obviously a model of a system with a physical
 $\rho(\omega)$ and a nuisance one.

\begin{figure}
\begin{center}
\includegraphics[width=0.8\textwidth,clip]{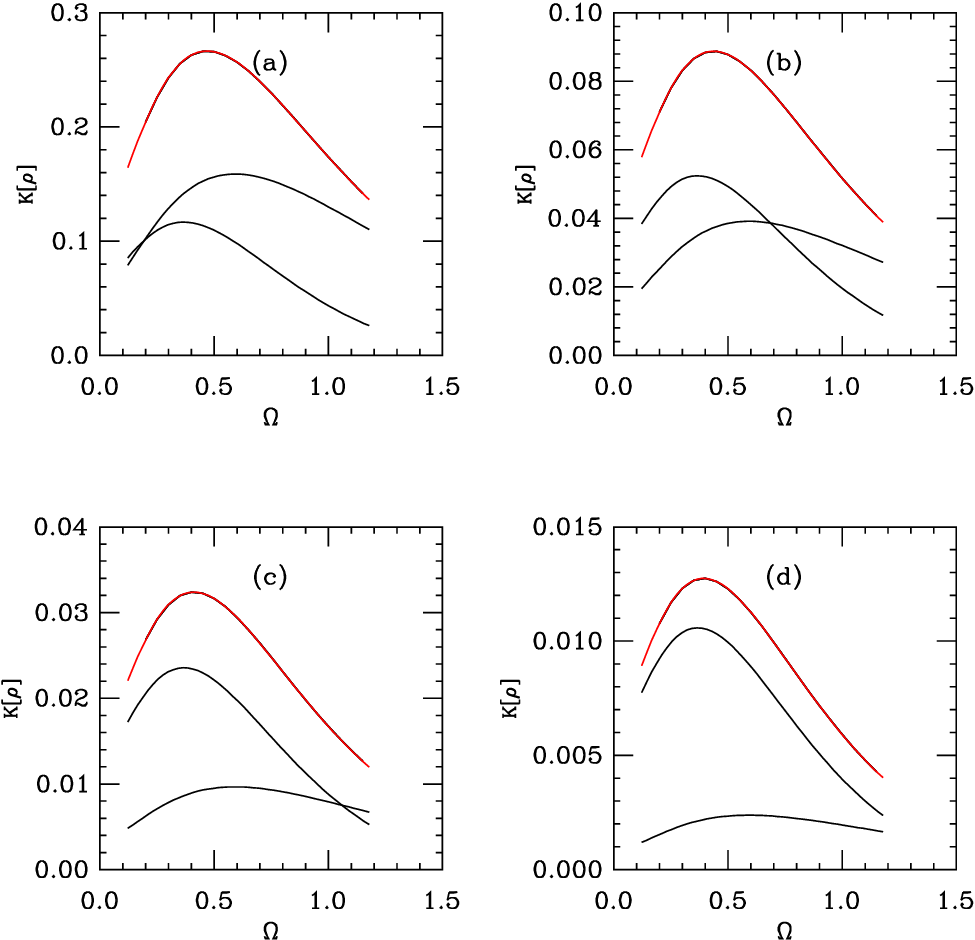}
\end{center}
\caption{$K[\rho;\Omega])$ when $C(t)$ is a sum of two exponentials and is exact. Panels are for different $t$ windows:
a) $2 \le t \le 10$,
(b) $4\le t \le 12$,
(c) $6\le t \le 14$,
and
(d) $8\le t\le 16$.  The top lines are the (identical) upper and lower bounds on $K[\rho;\Omega]$ in black plus the expected result in red. 
The two lower curves show the contributions of 
the individual states.
\label{fig:teste}}
\end{figure}

Fig.~\ref{fig:teste} presents a reconstruction of $K[\rho;\Omega]$
from an exact correlator with $Z_1=0.3$, $M_1=0.4$, $Z_2=1.0$, $M_2=0.7$ where the smearing function
 $\bar K(x)$is a fourth-order Chebyshev reconstruction of the Lorentzian smearing in Eq.~\ref{eq:lorentz}, with
 $\Delta=0.3$. The four plots are from tine intervals with 
 (a) $2 \le t \le 10$,
(b) $4\le t \le 12$,
(c) $6\le t \le 14$,
and
(d) $8\le t\le 16$. There are four curves in the figure. The top curve is actually two curves, both in black, the
upper and lower bounds of $K[\rho;\Omega]$ computed via the interior point method. The algorithm, designed to
find bounds on $K[\rho]$, in fact finds the actual value of $K[\rho]$ when the input correlator is known exactly.
The third curve, in red, is the expected result, $K[\rho,\Omega]$ computed trivially as
 $Z_1 K(M_1,\Omega)+Z_2 K(M_2,\Omega)$.
I have multiplied this curve by 0.995 to pull it slightly away; the value of $K[\rho;\Omega)]$ to which the upper and lower
bounds collapse is the correct result. Finally, the two lower curves are the individual contributions of the two terms in the exponential.
Each of them is a broad structure peaked at $\Omega$ equal to its mass value. As expected, moving the window of $t$ values
farther out suppresses the contribution of the heavier state.

\begin{figure}
\begin{center}
\includegraphics[width=0.6\textwidth,clip]{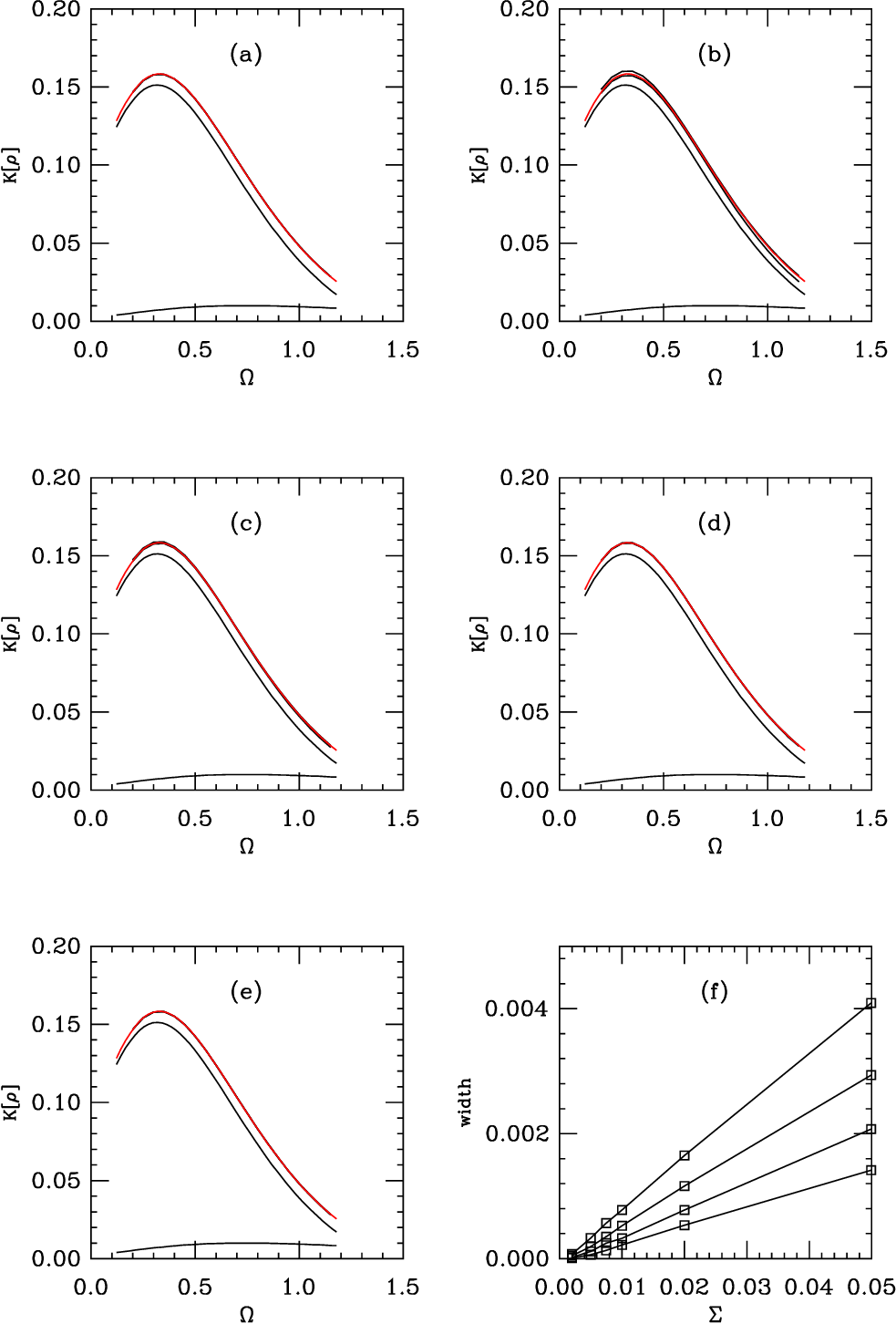}
\end{center}
\caption{ A set of results for $K[\rho;\Omega]$ from an input correlator which is a sum of two exponentials, over the range $6\le t\le 12$.
The function $K(x) $ is the fourth order Chebyshev approximation to a Lorentzian with $\Delta=0.3$.
As in Fig.~\protect{\ref{fig:teste}}, the family of curves in panels (a)-(e) show the bounds on $K[\rho]$,
 the expected result (in red)
and below, the contributions from the two exponentials.
In panels (c)-(e) the red line overlies the bounds. Panel (a) assumes exact data.
Panels (b)-(e) show the same curves but with various choices of noise in the data $\Delta C(t)=\Sigma C(t)$ and stabilization parameter $\sigma_0^2$:
(b) $\Sigma=0.02$, $\sigma_0^2=0.04$;
(c) $\Sigma=0.01$, $\sigma_0^2=0.02$;
(d)$\Sigma=0.005$, $\sigma_0^2=0.01$;
(e)  $\Sigma=0.0025$, $\sigma_0^2=0.005$.
Finally, panel (f) shows the ``width'' (difference between the upper bound and lower bound's primal objective) as a function of $\Sigma$ for four
$\sigma_0^2$ values: from the top, they are 0.04, 0.02, 0.01, 0.0005.
\label{fig:i2figs}}
\end{figure}

Next we can consider noisy data, varying the noise and the stabilization parameter $\sigma_0^2$. An example is shown in Fig.~\ref{fig:i2figs}.
There are two exponentials:  $Z_1=1$, $M_1=0.3$, $Z_2=2$, $m_2=0.8$. The result for $K[\rho;\Omega]$ is shown in panel (a); it
is basically identical to what was shown in Fig.~\ref{fig:teste}. Then I consider noisy data,  where $\Delta C(t)=\Sigma C(t)$.
Four choices for $\Sigma$ and $\sigma_0^2$ are shown in panels (b)-(e). The upper and lower bounds remain very close.
Finally, in panel (f), I show the `width'' (difference between the upper bound and lower bound's primal objective) as a function of $\Sigma$ for four
$\sigma_0^2$ values: from the top, they are 0.04, 0.02, 0.01, 0.0005. Pretty clearly, the bounds collapse onto each other as the noise
in the data decreases.

The second ideal example is motivated by the spectral density appropriate to hadronic vacuum polarization.
 The rho meson couples to a pion loop,
modifying its propagator.
Such models are a staple of the analysis of lattice calculations of hadronic vacuum polarization
\cite{Klingl:1996by,Aubin:2006xv,Bernecker:2011gh,Jegerlehner:2011ti,Aubin:2015rzx,Chakraborty:2016mwy,Erben:2019nmx}.
My version of the model \cite{DeGrand:1990ip}
is based on an even earlier paper by Brown and Gobel \cite{Brown:1968zza}.
The obvious physics question is: Starting with $C(t)$, what $K[\rho]$ can be seen?

\begin{figure}
\begin{center}
\includegraphics[width=0.8\textwidth,clip]{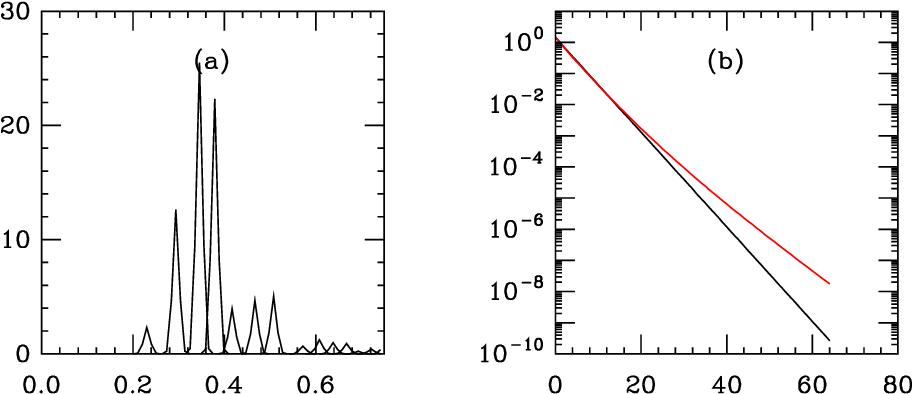}
\end{center}
\caption{ Comparison of $\rho(\omega)$ from the resonance model (on the left)
 and the resulting Euclidean $C(t)$ (on the right). Here $g^R_{VPP}=6.0$,
 $m_\pi=0.065$, $m_V=0.35$, $L=64$.
On the right, the black line is the contribution from a single, stable vector meson and the red line
is the sum of all contributions. On the left, the spikes are representations
of the delta functions for the finite volume
full result, scaled appropriately.
\label{fig:resmilc}}
\end{figure}

In finite volume, the rho propagator $G_L(\omega)$ has a set of poles at $\omega=i\Omega$. The interaction with pions shifts the
mass of the rho meson away from $\mu_R$. There are also a set of poles associated with pairs of pions.
They will appear in $G(t)$ as a set of extra exponentials. But the propagator is otherwise real.
In infinite volume the mostly pionic poles coalesce into a branch cut and combine with the bare rho
to give it a width. The propagator from my model is is
\beea
G_L(\omega)^{-1} &=& \omega^2 + \mu^2 - \Pi_L(\omega) \nonumber \\
&=&  [1+S_L'(0)]\left[  \omega^2 + \mu_R ^2 - 
 \frac{4\omega^4}{3L^3}  (g^R_{VPP})^2   \sum_n \frac{p_n^2}{16E_n^5(\omega^2+4E_n^2)} \right].
\nonumber \\
\label{eq:fullrho}
\eea
with $\vec p_n= (2\pi/L)\vec n$ and $E_n^2=p_n^2+m_\pi^2$.
(Details are provided in the Appendix.)
An example of a spectral density and correlator, mocking up the $a=0.09$ data set of 
Ref.~\cite{Davies:2019efs}, is displayed in Fig.~\ref{fig:resmilc}.
The model parameters are $m_V=\mu_r=0.35$ (the rho mass), $m_\pi=0.085$,  $g^R_{VPP}=6$, and $L=64$.

\begin{figure}
\begin{center}
\includegraphics[width=0.8\textwidth,clip]{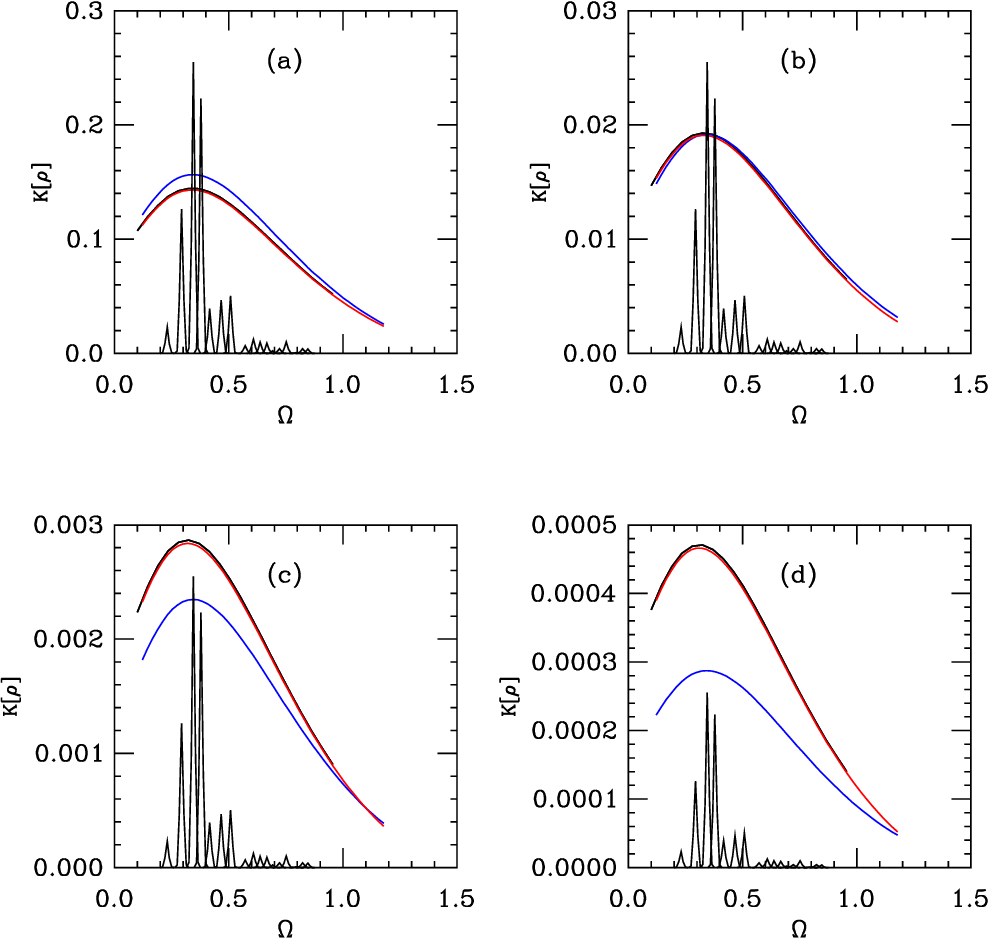}
\end{center}
\caption{$K[\rho;\Omega])$ computed with the fourth-order Chebyshev approximation to a Lorentzian, with $\Delta=0.3$,
from the model of the rho propagator in Eq.~\protect{\ref{eq:fullrho}}. Panels are for different $t$ windows:
a) $6 \le t \le 18$,
(b) $12 \le t \le 24$,
(c) $18 \le t \le 30$,
and
(d) $24\le t\le 36$.  The top lines are the (identical) upper and lower bounds on $K[\rho;\Omega]$ in black plus the expected result in red. 
The blue line is the contribution of a single exponential corresponding to the bare rho mass, $C(t)=1/(2m_V)\exp(-m_V t)$.\label{fig:testrho}}
\end{figure}

$K[\rho;\Omega]$ from the $N=4$ $\Delta=0.3$ Chebyshev-approximated Lorentzian is shown in Fig.~\ref{fig:testrho}.
The polynomial in the dual problem is degree 12 and the model for the rho produces  16 poles (or a sum of 16 exponentials).
Again, $K[\rho]$  is determined exactly when the input $C(t)$ is exact.
There is a blue line in the plot, the  contribution of a single exponential,
$C(t)=1/(2m_V)\exp(-m_V t)$, the result for a stable rho.
As we see from the right hand panel of Eq.~\ref{fig:resmilc}, the true correlator  and the single particle correlator are nearly
identical at small $t$, they produce nearly identical $K[\rho,\Omega]$'s when only small $t$ points are included.
I have also superimposed the true spectral function (as a set of smeared Gaussians with correct relative scales) to illustrate
the averaging from $K(x)$.

\subsection{Tests with  real Monte Carlo data sets \label{sec:details} }

The actual Monte Carlo data sets I possess have similar structure  to the idealized  two-exponential examples of the last subsection.

A long description of the construction of the
 the data sets used in this project can be found   in Ref.~\cite{DeGrand:2023hzz}. Here is a quick summary:

The gauge action  is the
 Wilson plaquette action, with the bare gauge
coupling $g_0$ parameterized by  $\beta = 2N_c / g_0^2$.
Two flavors of degenerate mass  Wilson-clover fermions are simulated.
Configurations are generated using
 the Hybrid Monte Carlo (HMC)  algorithm \cite{Duane:1986iw,Duane:1985hz,Gottlieb:1987mq}
with a multi-level Omelyan integrator \cite{Takaishi:2005tz} and
multiple integration time steps \cite{Urbach:2005ji}
with one level of mass preconditioning for the fermions \cite{Hasenbusch:2001ne}.

The fermion action uses normalized hypercubic
 smeared links~\cite{Hasenfratz:2001hp,Hasenfratz:2007rf,DeGrand:2012qa} as gauge connections.
Simulations use the
arbitrary $N_c$ implementation of Ref.~\cite{DeGrand:2016pur}.
The action is written in terms of the hopping parameter $\kappa=(2m_0^q a+8)^{-1}$
rather than the bare quark mass $m_0^q$ and the lattice spacing $a$.
The clover coefficient is fixed to its tree level value, $c_{\text{SW}}=1$.
 The gauge fields obey periodic
boundary conditions; the fermions are periodic in space and antiperiodic in time.
Lattice volumes are  $L^3\times T = 24^3\times 32$   sites.

To put the data set in context, the  flow parameter   \cite{other,Luscher:2010iy} in lattice units
is $t_0/a^2=2.38(2)$ at $\beta=5.4$, according to Ref.~\cite{DeGrand:2023hzz}.
With $t_0=0.15$ fm from the compilation in Ref.~\cite{Sommer:2014mea}, the lattice spacing is about 0.1 fm.

The data sets I will present are all point-to-point correlators. Comparisons to model results use
masses and decay constants from a standard analysis involving smeared sources and smeared and point sinks.
I will focus on the vector correlator, at $\beta=5.4$, $\kappa=0.127$. The data set consists of 90 lattices.

\begin{figure}
\begin{center}
\includegraphics[width=0.8\textwidth,clip]{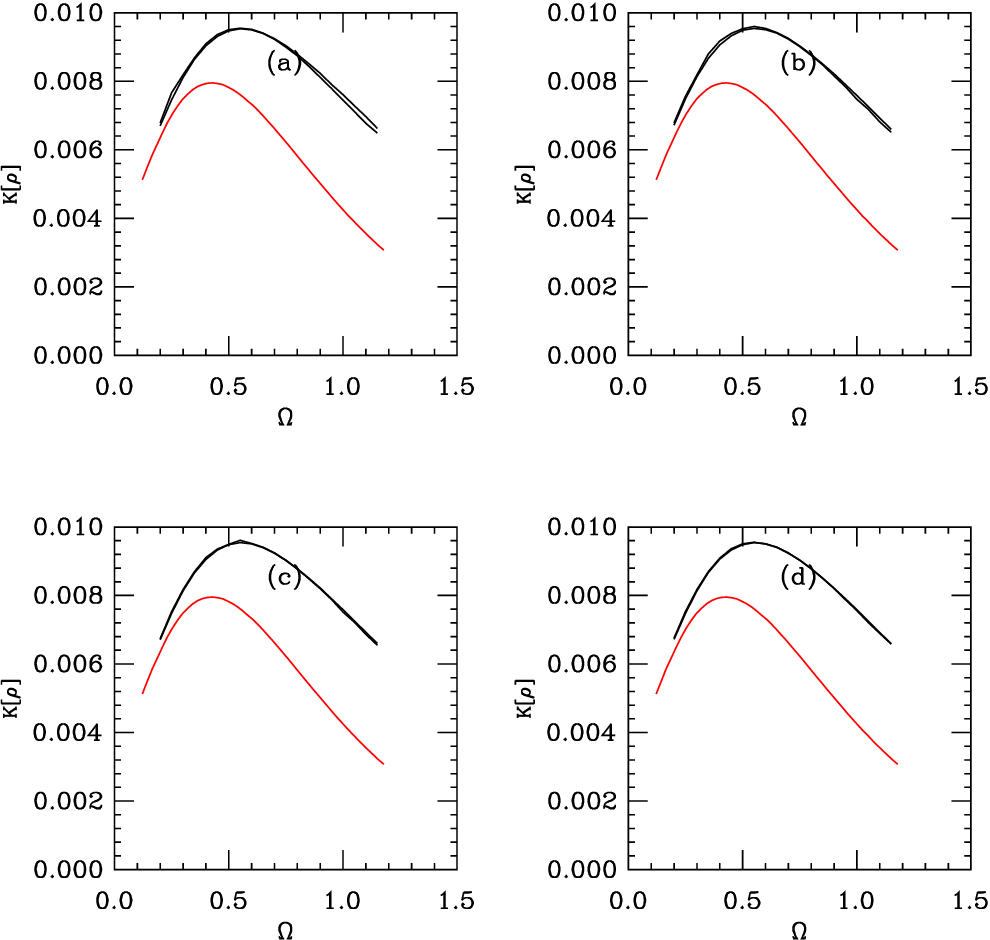}
\end{center}
\caption{ 
$K[\rho;\Omega]$ from a
point to point rho correlator, $\beta=5.4$, $\kappa=0.127$.
The range of times kept is $t_{min}=4$ to
(a) $ t_{max} = 8$,
(b) $ t_{max} = 10$,
(c) $ t_{max} = 12$,
and
(d) $t_{max} = 14$. 
The black lines are the bounds on $K[\rho;\Omega]$ from the solution to the interior point problem. The red line is the calculation of the
contribution of a single stable rho using known parameters from a standard fit, as described in the text.
\label{fig:krhot}}
\end{figure}

\begin{figure}
\begin{center}
\includegraphics[width=0.8\textwidth,clip]{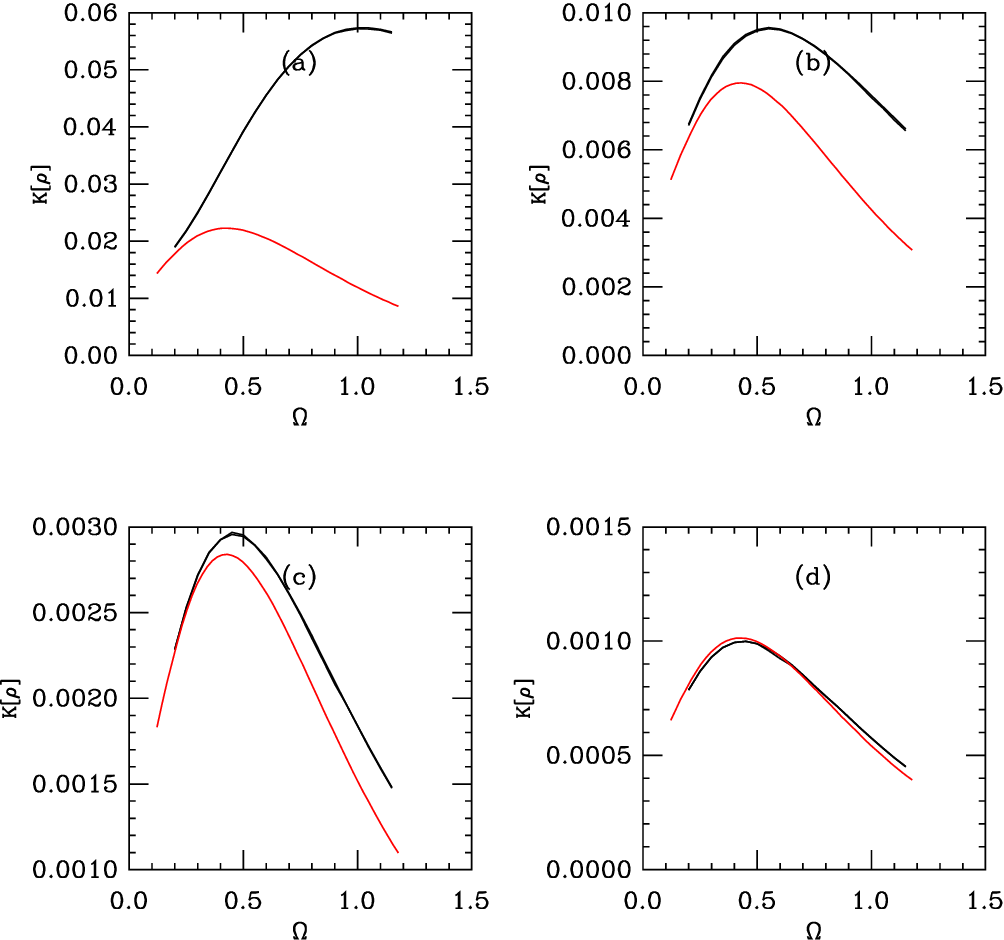}
\end{center}
\caption{ 
$K[\rho;\Omega]$ from ``windows'' of time intervals, for a
point to point rho correlator, $\beta=5.4$, $\kappa=0.127$.
The range of times kept is 
(a) $2 \le t \le 10$,
(b) $4\le t \le 12$,
(c) $6\le t \le 14$,
and
(d) $8\le t\le 16$.
The black lines are the bounds on $K[\rho;\Omega]$ from the solution to the interior point problem.
 The red line is the calculation of the
contribution of a single stable rho using known parameters from a standard fit, as described in the text.
\label{fig:krhow}}
\end{figure}

Fig.~\ref{fig:krhot} shows $K[\rho;\Omega]$ from the usual Chebyshev - approximated Gaussian, fixing $t_{min}=4$ and varying $t_{max}$
from 8 to 14 in panels (a)-(d).  The stabilization parameter $\sigma_0^2$ is set to 0.02.
Pretty obviously, $K[\rho;\Omega]$ is nearly independent of $t_{max}$. This is of course one of the  stability checks
to perform in a real analysis. However, the ``bump'' in $K[\rho;\Omega]$ occurs at about 0.6 while the measured rho mass in lattice units
(from a standard fit to exponentials) is about 0.51.
The coupling of the point source to the rho is also known; 
$\svev{p |  V_j | \rho}= m_\rho^2 f_\rho$ and (also in lattice units) $f_\rho=1.08$.
The expected rho contribution to the correlator is
\bee
C_\rho(t) = \frac{(m_\rho^2 f_\rho)^2}{2m_\rho}\exp(-m_\rho t).
\ee
It generates a $K[\rho;\Omega]$ which is shown as the red line in Fig.~\ref{fig:krhot}.
 From previous  figures, we know what is going on: 
physics at higher mass is participating in the correlator -- and in $K[\rho;\Omega]$. To see the small $\Omega$ part of the spectrum,
we need to increase $t_{min}$.
This is shown in Fig.~\ref{fig:krhow}. At larger $t_{min}$ the fraction of the correlator due to the rho itself increases. This is, of course,
just the analog of walking out in time until the effective mass stabilizes
 when one is fitting an ordinary correlator  $C(t)$.

If we wanted to produce a real number from the interior point procedure, we would have to include the effects of statistical
errors. The only way to do this that I can think of is to fold the calculation of $K[\rho;\Omega]$ into a jackknife.
Three figures illustrate what this gives, for the example data set  of the previous pictures. In order to expose how results depend on the
stabilization parameter $\sigma_0^2$, I will present pictures related to
$K[\rho;\Omega]$ at one value of $\Omega$, $\Omega=0.7$. I performed a single-elimination jackknife over the four  $t$ windows
of Fig.~\ref{fig:krhow}. Here the convergence criterion is set to $\epsilon=0.00025$ for all windows.

\begin{figure}
\begin{center}
\includegraphics[width=0.8\textwidth,clip]{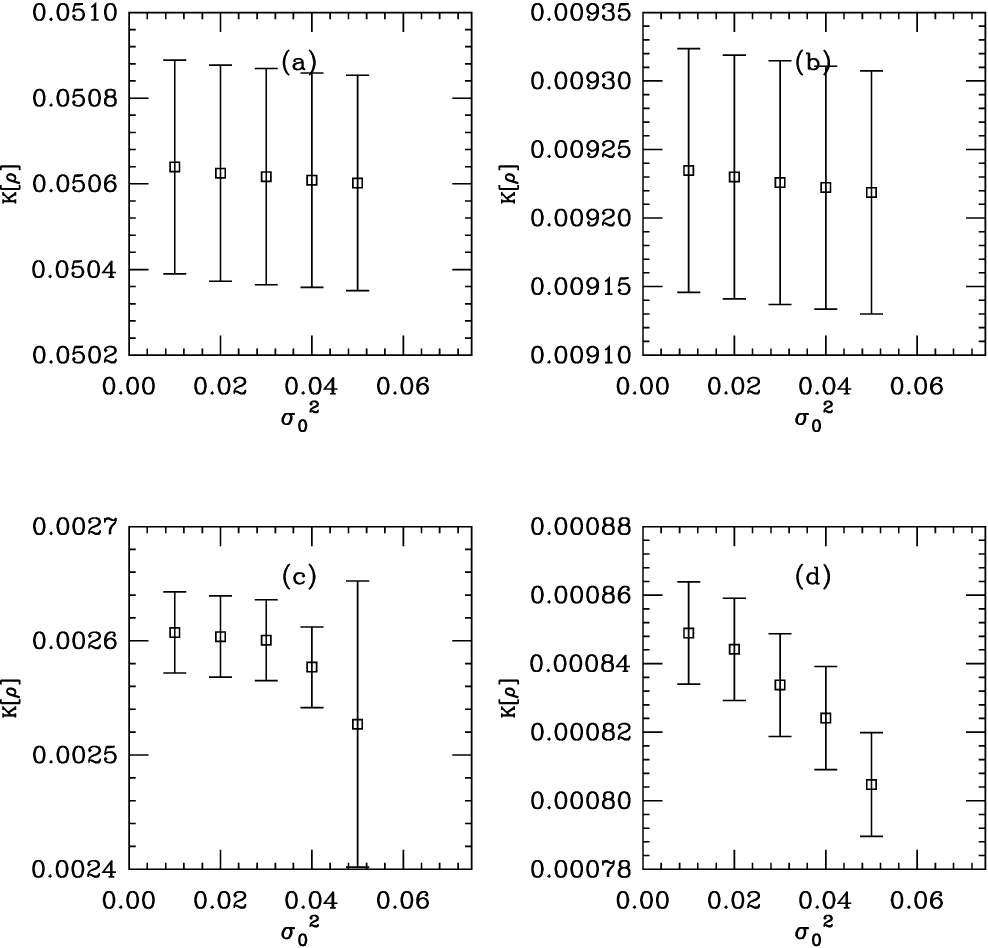}
\end{center}
\caption{ Jackknife averages of the upper bound on $K[\rho;\Omega]$ at $\Omega=0.7$  for a
point to point rho correlator, $\beta=5.4$, $\kappa=0.127$,
as a function of $\sigma_0^2$. The four panels are for time intervals of
(a) $2 \le t \le 8$,
(b) $4\le t \le 10$,
(c) $6\le t \le 12$,
and
(d) $8\le t\le 14$.
\label{fig:krhoj}}
\end{figure}

\begin{figure}
\begin{center}
\includegraphics[width=0.8\textwidth,clip]{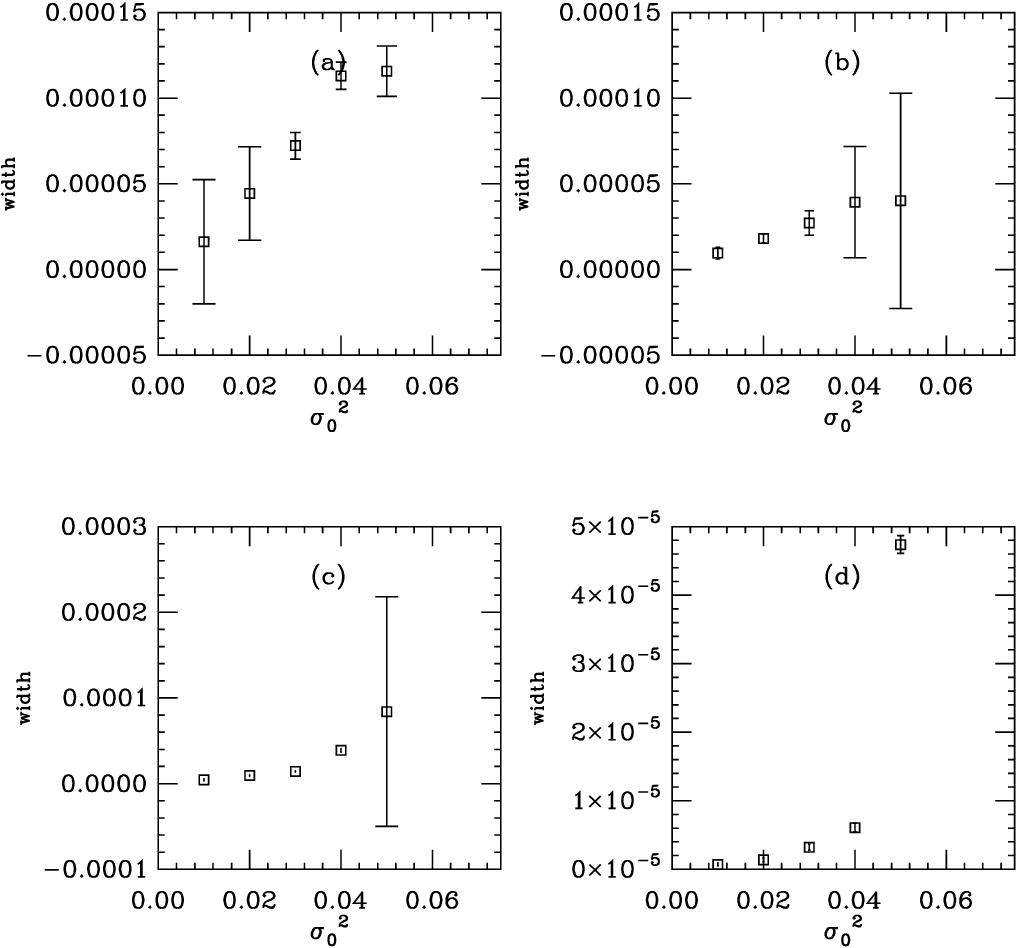}
\end{center}
\caption{ Jackknife averages  of the ``width'' of of $K[\rho;\Omega]$ 
(the difference between the upper and lower bounds of $K[\rho;\Omega]$)
at $\Omega=0.7$  for a
point to point rho correlator, $\beta=5.4$, $\kappa=0.127$,
as a function of $\sigma_0^2$. The four panels are for time intervals of
(a) $2 \le t \le 8$,
(b) $4\le t \le 10$,
(c) $6\le t \le 12$,
and
(d) $8\le t\le 14$. 
\label{fig:widthj}}
\end{figure}

Fig.~\ref{fig:krhoj} shows  the lower bound on $K[\rho;\Omega]$ itself. 
The dependence on $\sigma_0^2$ grows with $t_{min}$, but not dramatically so.
Fig.~\ref{fig:widthj} shows jackknife averages  of the ``width'' of $K[\rho;\Omega]$,
the difference between the upper and lower bounds of $K[\rho;\Omega]$. It is quite small compared to what is shown in Fig:~\ref{fig:krhoj}.
For all practical purposes, with this data set the algorithm produces a value for $K[\rho;\Omega]$, not just a set of bounds.

\begin{figure}
\begin{center}
\includegraphics[width=0.8\textwidth,clip]{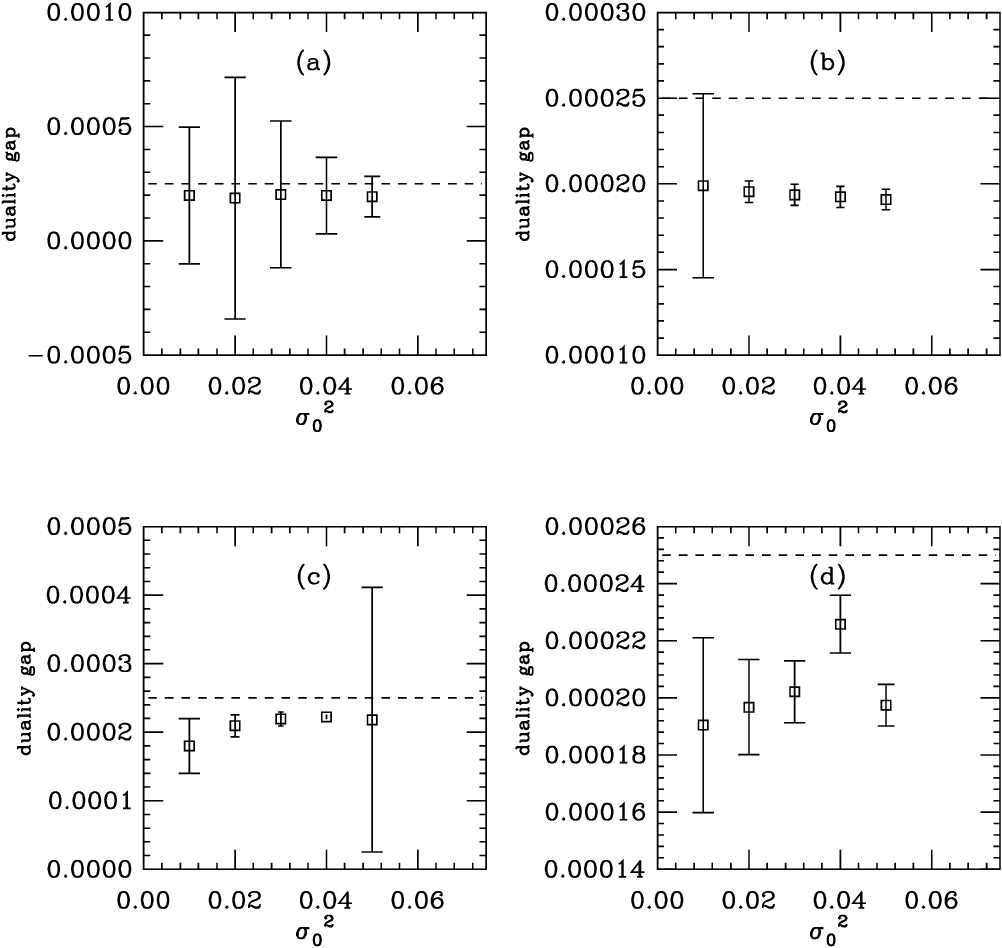}
\end{center}
\caption{ 
Jackknife averages  of the duality gap of of $K[\rho;\Omega]$ 
at $\Omega=0.7$  for a
point to point rho correlator, $\beta=5.4$, $\kappa=0.127$,
as a function of $\sigma_0^2$.  The accuracy of the solution to the interior point problem
is $\epsilon=0.00025$ a.
The four panels are for time intervals of
(a) $2 \le t \le 8$,
(b) $4\le t \le 10$,
(c) $6\le t \le 12$,
and
(d) $8\le t\le 14$.
The dotted line shows the value of the convergence parameter $\epsilon$.
\label{fig:dgapj}}
\end{figure}

Finally, Fig.~\ref{fig:dgapj} shows the average value of the duality gap. This is a quantity to check to make sure that the
algorithm is well behaved. The duality gap should be about the size of the $\epsilon$ parameter -- the desired accuracy of the algorithm.
The horizontal dotted line is the value of $\epsilon$ input to the algorithm.
The size of the fluctuation in the duality gap  is also a useful (indirect) diagnostic: cases where the algorithm stalls or freezes for one or more
jackknife data set are not uncommon when the convergence parameter is set too aggressively ($\epsilon$ set too small);
this will appear in the jackknife uncertainty, since the duality gap will jump to an order - unity number.
(Of course, one can always examine the actual data file that goes into the jackknife, but the picture is easier to look at.)

I regard these tests as very positive endorsements of the method.

\section{Concluding remarks}

The purpose of this note was to advertise the work of Refs.~\cite{Lawrence:2024hjm,Abbott:2026wdw,Mutzel:2026vyw}
by applying it to  a set of simple trial cases. The ideas (especially those of Ref.~\cite{Abbott:2026wdw}) are a novel
approach to the ill-posed problem of passing from a discrete set of Euclidean observations to a statement
about a quantity built as an integral over a continuous Minkowski space variable, $K[\rho]$.
It is a remarkable construction: the goal of finding a minimum value of $K[\rho]$ can be written
 (with some assumptions) as a polynomial matrix problem as its dual. This problem involves a 
 continuous variable (called $x$, a function of $\omega$, in the text). The values of the data measured at discrete 
 parameter values (Euclidean time, in the examples) are a discrete set of constraints. The transformation of
the polynomial matrix problem into a semidefinite matrix problem replaces the continuous $x$ by a discrete index, the power of the polynomial.
And the dual of the dual semidefinite matrix problem is a discrete sum equal to $K[\rho]$.

The construction also has some remarkable practical properties: the bounds on $K[\rho]$ have a natural and well defined limit as the noise in the
data falls to zero.. And in many cases, the zero noise limit is ``zero width'' --it is not a bound. In the case where the spectral function is a sum of
delta functions, the exact-noise limit is known exactly. And that is the case for all lattice calculations done in any finite volume.
Tests with what I think are typical lattice data sets (though at small volumes) show that the bounds are very tight.

The real goal of the algorithm is to compute bounds on $K[\rho]$. I can probably be forgiven for trying to extend this goal to something
which is more closely related to a calculation of $\rho(\omega)$ smeared by a function which is centered around some fiducial frequency $\Omega$. 
The method can, in fact produce such quantities, but the algorithm I coded did not allow for a narrow smearing.

Can  a calculation of $K[\rho;\Omega]$ be turned into a statement about $\rho(\omega)$? The example of the rho propagator shown in Fig.~\ref{fig:testrho} hints
that this may not be so easy to do. Maybe it is necessary to assume some functional form for $\rho(\omega)$ which has a set of tunable parameters $p$,
pass it through the same filter as the data to produce its own $K[\rho;p]$, and tune the parameters to fit $K[\rho;p]$, to $K[\rho]$.
All $\rho(\omega)$'s on a finite lattice can be written as a sum of delta functions,
 so the choice of a fitting function
is unique: $\rho(\omega)= \sum_i Z_i\delta(\omega-M_i)$.
It may be necessary to work with a family of $K$'s, like the examples beginning at different values of $t_{min}$.
Refs.~\cite{Bennett:2024cqv,TELOS:2025ash} might provide the template of such a procedure.

The bottleneck with the method is that the interior point algorithm is not very robust. Maybe it is better to say that my implementation of the
algorithm is not very robust. An obvious project would be to document something better, specialized to lattice problems.

And to conclude: there is a huge  literature applying optimization methods to problems in theoretical particle physics.
(A few recent papers are Refs.~\cite{Simmons-Duffin:2016gjk,Lin:2025iir,Mecaj:2026kji,Bocchia:2026lty};
I chose them because the authors were associated with summer schools I attended.)
Refs.~\cite{Lawrence:2024hjm,Abbott:2026wdw,Mutzel:2026vyw} are the first lattice-related visits to this literature. Maybe there are
more ideas from it, which might be useful in a lattice context.

\begin{acknowledgments}
Thanks to Will Jay for correspondence.
I wrote my own interior point codes and incorporated routines
 from the Numerical Recipes series \cite{Press:2007ipz}  in them.
My computer code for the lattice data is based on the publicly available package of the
 MILC collaboration~\cite{MILC}. The version I use was originally developed by Y.~Shamir and B.~Svetitsky.
\end{acknowledgments}

\appendix
%%%%%%%%%%%%%%%%%%%%%%%%%%%%%%%%%%%%%%%%%%%%%%%%%%%%%%%%%%%%%%%%%%%%%%
\section{Background for Eq.~\protect{\ref{eq:fullrho}}}
%%%%%%%%%%%%%%%%%%%%%%%%%%%%%%%%%%%%%%%%%%%%%%%%%%%%%%%%%%%%%%%%%%%%%%
Assume  that the rho propagator is given by a Schwinger - Dyson equation
\bee
G_L(\omega) = G^0(\omega) + G^0(\omega) \Pi_L(\omega) G_L(\omega).
\ee
where $\omega$ is as Euclidean frequency, we
we are working in a box of size $L$, and $G^0(\omega)$ is a bare propagator with a bare mass $\mu$
\bee
G^0(\omega) = (\omega^2 + \mu^2)^{-1}.
\ee
The box quantizes spatial momenta as $p_j=(2\pi/L) n_j$.
The quantity $ \Pi_L(\omega)$ is the one loop $\pi\pi$ vacuum polarization. 
The coupling term is 
\bee
{\cal L}= g_{VPP} J_\mu V^\mu
\ee
with
\bee
J_\mu = -i [\phi^\dagger \partial_\mu \phi - \phi \partial_\mu \phi^\dagger]
\ee
in terms of the vector field $V^\mu$ and the pion field $\phi$.
Take pion propagators
as $(p_0^2+ p_n^2+m_\pi^2)^{-1}$, work in an infinitely long temporal lattice, orient the
polarization of the vector meson along $\hat z$, and then
\beea
\Pi_L(\omega) &=& \frac{4}{L^3}\sum_n \int\frac{dq_0}{2\pi} \frac{g_{VPP}^2 (\vec p_n \cdot \hat z)^2}
{[(q_0^2+p_n^2+m_\pi^2)[(q_0+\omega)^2 + p_n^2+m_\pi^2]} \nonumber \\
&=&  \frac{4}{L^3}\sum_n\frac{g_{VPP}^2 (\vec p_n \cdot \hat z)^2}{E_n(\omega^2+4E_n^2)} \nonumber \\
\eea
with $E_n^2=p_n^2+m_\pi^2$.
This expression is ultraviolet divergent. A useful way to proceed
is to subtract it twice at $\omega^2=0$ to write it as
\bee
\Pi_L(\omega) = S_L(0) + \omega^2 S_L'(0) + \frac{4\omega^4}{3L^3}\sum_n \frac{g_{VPP}^2 p_n^2}{16E_n^5(\omega^2+4E_n^2)}
\ee
(I've averaged over polarization directions for a simpler numerator.) Eq.~\ref{eq:fullrho} then follows.
The subtraction has renormalized $\mu$ and $g_{VPP}$ into $\mu_R$ and $g^R_{VPP}$.


\begin{thebibliography}{0}%
\makeatletter
\providecommand \@ifxundefined [1]{%
 \@ifx{#1\undefined}
}%
\providecommand \@ifnum [1]{%
 \ifnum #1\expandafter \@firstoftwo
 \else \expandafter \@secondoftwo
 \fi
}%
\providecommand \@ifx [1]{%
 \ifx #1\expandafter \@firstoftwo
 \else \expandafter \@secondoftwo
 \fi
}%
\providecommand \natexlab [1]{#1}%
\providecommand \enquote  [1]{``#1''}%
\providecommand \bibnamefont  [1]{#1}%
\providecommand \bibfnamefont [1]{#1}%
\providecommand \citenamefont [1]{#1}%
\providecommand \href@noop [0]{\@secondoftwo}%
\providecommand \href [0]{\begingroup \@sanitize@url \@href}%
\providecommand \@href[1]{\@@startlink{#1}\@@href}%
\providecommand \@@href[1]{\endgroup#1\@@endlink}%
\providecommand \@sanitize@url [0]{\catcode `\\12\catcode `\$12\catcode
  `\&12\catcode `\#12\catcode `\^12\catcode `\_12\catcode `\%12\relax}%
\providecommand \@@startlink[1]{}%
\providecommand \@@endlink[0]{}%
\providecommand \url  [0]{\begingroup\@sanitize@url \@url }%
\providecommand \@url [1]{\endgroup\@href {#1}{\urlprefix }}%
\providecommand \urlprefix  [0]{URL }%
\providecommand \Eprint [0]{\href }%
\providecommand \doibase [0]{https://doi.org/}%
\providecommand \selectlanguage [0]{\@gobble}%
\providecommand \bibinfo  [0]{\@secondoftwo}%
\providecommand \bibfield  [0]{\@secondoftwo}%
\providecommand \translation [1]{[#1]}%
\providecommand \BibitemOpen [0]{}%
\providecommand \bibitemStop [0]{}%
\providecommand \bibitemNoStop [0]{.\EOS\space}%
\providecommand \EOS [0]{\spacefactor3000\relax}%
\providecommand \BibitemShut  [1]{\csname bibitem#1\endcsname}%
\let\auto@bib@innerbib\@empty
%</preamble>
\end{thebibliography}%


\begin{thebibliography}{99}


%\cite{Hashimoto:2026emk}
\bibitem{Hashimoto:2026emk}
The subject has a very large literature; a recent review is
S.~Hashimoto,
``Smeared spectral functions from lattice QCD: opportunities and challenges,''
[arXiv:2609.02239 [hep-lat]].
%2 citations counted in INSPIRE as of 30 Nov 2026


%\cite{Lawrence:2024hjm}
\bibitem{Lawrence:2024hjm}
S.~Lawrence,
``Model-free spectral reconstruction via Lagrange duality,''
[arXiv:2408.11766 [hep-lat]].

%
%\cite{Abbott:2026wdw}
\bibitem{Abbott:2026wdw}
R.~Abbott, S.~Fields, W.~I.~Jay, P.~Oare and M.~Saccardi,
``Causal bootstrap: Bounding smeared spectral functions from nonperturbative Euclidean data,''
Phys. Rev. D \textbf{114}, no.7, 074510 (2026)
doi:10.1103/m9kj-y6t3
[arXiv:2605.20509 [hep-lat]].

%\cite{Mutzel:2026vyw}
\bibitem{Mutzel:2026vyw}
S.~Mutzel and A.~Tilloy,
``Certified spectral functions from lattice Monte Carlo data,''
[arXiv:2606.09791 [hep-lat]].



%\cite{Gambino:2020crt}
\bibitem{Gambino:2020crt}
P.~Gambino and S.~Hashimoto,
``Inclusive Semileptonic Decays from Lattice QCD,''
Phys. Rev. Lett. \textbf{125}, no.3, 032001 (2020)
doi:10.1103/PhysRevLett.125.032001
[arXiv:2005.13730 [hep-lat]].




%\cite{Simmons-Duffin:2015qma}
\bibitem{Simmons-Duffin:2015qma}
D.~Simmons-Duffin,
``A Semidefinite Program Solver for the Conformal Bootstrap,''
JHEP \textbf{06}, 174 (2015)
doi:10.1007/JHEP06(2015)174
[arXiv:1502.02033 [hep-th]].



%\cite{Mehrota}
\bibitem{Mehrota}
S.~Mehrota,
``On the implementation. of a primal-dual interior point method,''
SIAM J.~Optim. {\bf 2} 575 (1992).



%%%%%%%%%%%%%%%%%%%%%%%%%%% rho papers

%\cite{Klingl:1996by}
\bibitem{Klingl:1996by}
F.~Klingl, N.~Kaiser and W.~Weise,
``Effective Lagrangian approach to vector mesons, their structure and decays,''
Z. Phys. A \textbf{356}, 193-206 (1996)
doi:10.1007/s002180050167
[arXiv:hep-ph/9607431 [hep-ph]].


%\cite{Aubin:2006xv}
\bibitem{Aubin:2006xv}
C.~Aubin and T.~Blum,
``Calculating the hadronic vacuum polarization and leading hadronic contribution to the muon anomalous magnetic moment with improved staggered quarks,''
Phys. Rev. D \textbf{75}, 114502 (2007)
doi:10.1103/PhysRevD.75.114502
[arXiv:hep-lat/0608011 [hep-lat]].


%\cite{Bernecker:2011gh}
\bibitem{Bernecker:2011gh}
D.~Bernecker and H.~B.~Meyer,
``Vector Correlators in Lattice QCD: Methods and applications,''
Eur. Phys. J. A \textbf{47}, 148 (2011)
doi:10.1140/epja/i2011-11148-6
[arXiv:1107.4388 [hep-lat]].


%\cite{Jegerlehner:2011ti}
\bibitem{Jegerlehner:2011ti}
F.~Jegerlehner and R.~Szafron,
``$\rho^0 - \gamma$ mixing in the neutral channel pion form factor $F_{\pi}^{e}$ and its role in comparing $e^+ e^-$ with $\tau$ spectral functions,''
Eur. Phys. J. C \textbf{71}, 1632 (2011)
doi:10.1140/epjc/s10052-011-1632-3
[arXiv:1101.2872 [hep-ph]].


%\cite{Aubin:2015rzx}
\bibitem{Aubin:2015rzx}
C.~Aubin, T.~Blum, P.~Chau, M.~Golterman, S.~Peris and C.~Tu,
``Finite-volume effects in the muon anomalous magnetic moment on the lattice,''
Phys. Rev. D \textbf{93}, no.5, 054508 (2016)
doi:10.1103/PhysRevD.93.054508
[arXiv:1512.07555 [hep-lat]].



%\cite{Chakraborty:2016mwy}
\bibitem{Chakraborty:2016mwy}
B.~Chakraborty, C.~T.~H.~Davies, P.~G.~de Oliviera, J.~Koponen, G.~P.~Lepage and R.~S.~Van de Water,
``The hadronic vacuum polarization contribution to $a_{\mu}$ from full lattice QCD,''
Phys. Rev. D \textbf{96}, no.3, 034516 (2017)
doi:10.1103/PhysRevD.96.034516
[arXiv:1601.03071 [hep-lat]].



%\cite{Erben:2019nmx}
\bibitem{Erben:2019nmx}
F.~Erben, J.~R.~Green, D.~Mohler and H.~Wittig,
``Rho resonance, timelike pion form factor, and implications for lattice studies of the hadronic vacuum polarization,''
Phys. Rev. D \textbf{101}, no.5, 054504 (2020)
doi:10.1103/PhysRevD.101.054504
[arXiv:1910.01083 [hep-lat]].






%\cite{DeGrand:1990ip}
\bibitem{DeGrand:1990ip}
T.~A.~DeGrand,
``Resonance masses from Monte Carlo simulations (with emphasis on the rho meson),''
Phys. Rev. D \textbf{43}, 2296-2300 (1991)
doi:10.1103/PhysRevD.43.2296



%\cite{Brown:1968zza}
\bibitem{Brown:1968zza}
L.~S.~Brown and R.~L.~Goble,
``Pion-Pion Scattering, Current Algebra, Unitarity, and the Width of the Rho Meson,''
Phys. Rev. Lett. \textbf{20}, 346-349 (1968)
doi:10.1103/PhysRevLett.20.346




%\cite{Davies:2019efs}
\bibitem{Davies:2019efs}
C.~T.~H.~Davies \textit{et al.} [Fermilab Lattice, LATTICE-HPQCD and MILC],
``Hadronic-vacuum-polarization contribution to the muon\textquoteright{}s anomalous magnetic moment from four-flavor lattice QCD,''
Phys. Rev. D \textbf{101}, no.3, 034512 (2020)
doi:10.1103/PhysRevD.101.034512
[arXiv:1902.04223 [hep-lat]].



%%%%%%%%%%%%%%%%%%%%%%%%%%%%%%%%%%%%%%%%%%%%%%%%%%%%%%%%%%%%%%%%%%%%%%%%%%%%
%\cite{DeGrand:2023hzz}
\bibitem{DeGrand:2023hzz}
T.~A.~DeGrand and E.~Wickenden,
``Lattice study of the chiral properties of large-Nc QCD,''
Phys. Rev. D \textbf{108}, no.9, 094516 (2023)
doi:10.1103/PhysRevD.108.094516
[arXiv:2309.12270 [hep-lat]].

%\cite{Duane:1986iw}
\bibitem{Duane:1986iw}
  S.~Duane and J.~B.~Kogut,
  ``The Theory of Hybrid Stochastic Algorithms,''
  Nucl.\ Phys.\ B {\bf 275}, 398 (1986).
  doi:10.1016/0550-3213(86)90606-1
  %%CITATION = doi:10.1016/0550-3213(86)90606-1;%%

%\cite{Duane:1985hz}
\bibitem{Duane:1985hz}
  S.~Duane and J.~B.~Kogut,
  ``Hybrid Stochastic Differential Equations Applied to Quantum Chromodynamics,''
  Phys.\ Rev.\ Lett.\  {\bf 55}, 2774 (1985).
  doi:10.1103/PhysRevLett.55.2774
  %%CITATION = doi:10.1103/PhysRevLett.55.2774;%%

%\cite{Gottlieb:1987mq}
\bibitem{Gottlieb:1987mq}
  S.~A.~Gottlieb, W.~Liu, D.~Toussaint, R.~L.~Renken and R.~L.~Sugar,
  ``Hybrid Molecular Dynamics Algorithms for the Numerical Simulation of Quantum Chromodynamics,''
  Phys.\ Rev.\ D {\bf 35}, 2531 (1987).
  doi:10.1103/PhysRevD.35.2531
  %%CITATION = doi:10.1103/PhysRevD.35.2531;%%

%\cite{Takaishi:2005tz}
\bibitem{Takaishi:2005tz}
  T.~Takaishi and P.~de Forcrand,
  ``Testing and tuning new symplectic integrators for hybrid Monte Carlo algorithm in lattice QCD,''
  Phys.\ Rev.\ E {\bf 73}, 036706 (2006).
  doi:10.1103/PhysRevE.73.036706
  [hep-lat/0505020].
  %%CITATION = doi:10.1103/PhysRevE.73.036706;%%


%\cite{Urbach:2005ji}
\bibitem{Urbach:2005ji}
  C.~Urbach, K.~Jansen, A.~Shindler and U.~Wenger,
  ``HMC algorithm with multiple time scale integration and mass preconditioning,''
  Comput.\ Phys.\ Commun.\  {\bf 174}, 87 (2006).
  doi:10.1016/j.cpc.2005.08.006
  [hep-lat/0506011].
  %%CITATION = doi:10.1016/j.cpc.2005.08.006;%%


%\cite{Hasenbusch:2001ne}
\bibitem{Hasenbusch:2001ne}
  M.~Hasenbusch,
  ``Speeding up the hybrid Monte Carlo algorithm for dynamical fermions,''
  Phys.\ Lett.\ B {\bf 519}, 177 (2001).
  doi:10.1016/S0370-2693(01)01102-9
  [hep-lat/0107019].
  %%CITATION = doi:10.1016/S0370-2693(01)01102-9;%%



%\cite{Hasenfratz:2001hp}
\bibitem{Hasenfratz:2001hp}
  A.~Hasenfratz and F.~Knechtli,
  ``Flavor symmetry and the static potential with hypercubic blocking,''
  Phys.\ Rev.\ D {\bf 64}, 034504 (2001).
  doi:10.1103/PhysRevD.64.034504
  [hep-lat/0103029].
  %%CITATION = doi:10.1103/PhysRevD.64.034504;%%




%\cite{Hasenfratz:2007rf}
\bibitem{Hasenfratz:2007rf}
  A.~Hasenfratz, R.~Hoffmann and S.~Schaefer,
  ``Hypercubic smeared links for dynamical fermions,''
  JHEP {\bf 0705}, 029 (2007).
  doi:10.1088/1126-6708/2007/05/029
  [hep-lat/0702028].
  %%CITATION = doi:10.1088/1126-6708/2007/05/029;%%

%\cite{DeGrand:2012qa}
\bibitem{DeGrand:2012qa}
  T.~DeGrand, Y.~Shamir and B.~Svetitsky,
  ``SU(4) lattice gauge theory with decuplet fermions: Schrodinger functional analysis,''
  Phys.\ Rev.\ D {\bf 85}, 074506 (2012).
  doi:10.1103/PhysRevD.85.074506
  [arXiv:1202.2675 [hep-lat]].
  %%CITATION = doi:10.1103/PhysRevD.85.074506;%%




%\cite{DeGrand:2016pur}
\bibitem{DeGrand:2016pur}
  T.~DeGrand and Y.~Liu,
  ``Lattice study of large $N_c$ QCD,''
  Phys.\ Rev.\ D {\bf 94}, no. 3, 034506 (2016)
  Erratum: [Phys.\ Rev.\ D {\bf 95}, no. 1, 019902 (2017)]
  doi:10.1103/PhysRevD.95.019902, 10.1103/PhysRevD.94.034506
  [arXiv:1606.01277 [hep-lat]].
  %%CITATION = doi:10.1103/PhysRevD.95.019902, 10.1103/PhysRevD.94.034506;%%
  
  
  
  %%%%%%%%%%%%% Flow refs %%%%%%%%%%%%%%%

%\cite{other}
\bibitem{other}
  R.~Narayanan and H.~Neuberger,
  ``Infinite N phase transitions in continuum Wilson loop operators,''
  JHEP {\bf 0603}, 064 (2006)
  doi:10.1088/1126-6708/2006/03/064
  [hep-th/0601210].
  %%CITATION = doi:10.1088/1126-6708/2006/03/064;%%
%
  M.~Luscher,
  ``Trivializing maps, the Wilson flow and the HMC algorithm,''
  Commun.\ Math.\ Phys.\  {\bf 293}, 899 (2010)
  doi:10.1007/s00220-009-0953-7
  [arXiv:0907.5491 [hep-lat]].
  %%CITATION = doi:10.1007/s00220-009-0953-7;%%

%\cite{Luscher:2010iy}
\bibitem{Luscher:2010iy}
  M.~L\"uscher,
  ``Properties and uses of the Wilson flow in lattice QCD,''
  JHEP {\bf 1008}, 071 (2010)
  Erratum: [JHEP {\bf 1403}, 092 (2014)]
  doi:10.1007/JHEP08(2010)071, 10.1007/JHEP03(2014)092
  [arXiv:1006.4518 [hep-lat]].
  %%CITATION = doi:10.1007/JHEP08(2010)071, 10.1007/JHEP03(2014)092;%%

%\cite{Sommer:2014mea}
\bibitem{Sommer:2014mea}
  R.~Sommer,
  ``Scale setting in lattice QCD,''
  PoS LATTICE {\bf 2013}, 015 (2014)
  doi:10.22323/1.187.0015
  [arXiv:1401.3270 [hep-lat]].
  %%CITATION = doi:10.22323/1.187.0015;%%

%%%%%%%%%%%%%%%%%%%%%%%%%%%%%%%%%%%%%%%%%%%%%%%%%%%%%%%%%%%%%%%%%%%%%%%%%%%%%


%%%%%%%%%%%%%%%%%%%%%%%%%%Fit through Backus-Gilbert %%%%%%%%%%%%%%%%%%%%%
%\cite{Bennett:2024cqv}
\bibitem{Bennett:2024cqv}
E.~Bennett, L.~Del Debbio, N.~Forzano, R.~C.~Hill, D.~K.~Hong, H.~Hsiao, J.~W.~Lee, C.~J.~D.~Lin, B.~Lucini and A.~Lupo, \textit{et al.}
``Meson spectroscopy from spectral densities in lattice gauge theories,''
Phys. Rev. D \textbf{110}, no.7, 074509 (2024)
doi:10.1103/PhysRevD.110.074509
[arXiv:2405.01388 [hep-lat]].
%42 citations counted in INSPIRE as of 25 Nov 2026

%\cite{TELOS:2025ash}
\bibitem{TELOS:2025ash}
E.~Bennett \textit{et al.} [TELOS],
``Chimera baryons and mesons on the lattice: A spectral density analysis,''
Phys. Rev. D \textbf{112}, no.7, 074515 (2025)
doi:10.1103/qkqx-xxb2
[arXiv:2506.19804 [hep-lat]].
%15 citations counted in INSPIRE as of 25 Nov 2026


%%%%%%%%%%%%%% Tasi-adjacent reviews %%%%%%%%%%%%%%%%%%%%%


%\cite{Simmons-Duffin:2016gjk}
\bibitem{Simmons-Duffin:2016gjk}
D.~Simmons-Duffin,
``The Conformal Bootstrap,''
doi:10.1142/9789813149441{\_}0001
[arXiv:1602.07982 [hep-th]].
%493 citations counted in INSPIRE as of 25 Nov 2026


%\cite{Lin:2025iir}
\bibitem{Lin:2025iir}
H.~W.~Lin,
``TASI lectures on Matrix Theory from a modern viewpoint,''
[arXiv:2508.20970 [hep-th]].
%26 citations counted in INSPIRE as of 25 Nov 2026



%\cite{Mecaj:2026kji}
\bibitem{Mecaj:2026kji}
B.~Me{\c{c}}aj, I.~Moult, H.~Stoffels, M.~T.~Walters and Y.~Xin,
``The EEC-Hedron: Positivity Bounds on Energy Correlators,''
[arXiv:2608.19322 [hep-th]].
%3 citations counted in INSPIRE as of 25 Nov 2026



%\cite{Bocchia:2026lty}
\bibitem{Bocchia:2026lty}
S.~Bocchia and A.~Guerrieri,
``Large $N$ hadron scattering bootstrap: massive pions and glueballs,''
[arXiv:2610.31578 [hep-th]].
%4 citations counted in INSPIRE as of 25 Nov 2026o

%%%%%%%%%%%%%%%%

%\cite{Press:2007ipz}
\bibitem{Press:2007ipz}
W.~H.~Press, S.~A.~Teukolsky, W.~T.~Vetterling and B.~P.~Flannery,
``Numerical Recipes in C: The Art of Scientific Computing,''
Cambridge University Press, 1988;
``Numerical Recipes: The Art of Scientific Computing (Third Edition),''
Cambridge University Press, 2007.




\bibitem{MILC} {\tt https://github.com/milc-qcd/milc\_qcd/}



\end{thebibliography}
\end{document}